\documentclass[11pt]{article}
\usepackage[utf8]{inputenc}
\usepackage[T1]{fontenc}
\usepackage{amsmath,amssymb}
\usepackage{graphicx}
\usepackage[margin=1in]{geometry}
\usepackage{hyperref}

\title{Mechanistic interpretability of a Gray--Scott emulator with sparse autoencoders}
\author{Simone Ciarella\textsuperscript{a}, Federica Riti\textsuperscript{a}\\[1ex]
  \small\textsuperscript{a}Netherlands eScience Center, Amsterdam, The Netherlands}
\date{}

\begin{document}

\maketitle

\begin{abstract}
Neural networks can reproduce complex physical dynamics, but how they
represent these dynamics internally is usually unknown. Sparse autoencoders
(SAEs) address this by rewriting the activations of a network as a sum of a few
features, each of which can be interpreted and tested on its own. We apply this
approach to a convolutional emulator of the Gray--Scott reaction--diffusion
model, which predicts the state of the system 100 simulation steps ahead. An
SAE trained on the last layer of the emulator, without access to the equations
or to any physical quantity, yields features that follow the local
concentrations, their spatial derivatives and the shape of the spots, and some
of them mark spots that are about to split. We decompose each prediction
exactly into the contributions of these features, and we test them by changing
them while the emulator runs. Amplifying or reversing one feature moves the
spots to the right or to the left, as its location on the spots predicts.
Removing the clearest marker of splitting has almost no effect, while removing
a group of seven features prevents a third of the splits. In a second emulator
trained on two regimes, a feature that separates elongated from compact spots
in one regime does not do so in the other, but switching it on there still
creates elongated spots, faster than a comparable change of the field itself.
Our results show that the features of an SAE can be linked to physical
quantities and tested directly inside the emulator. They also show that a
feature can accompany an event without causing it, and that the meaning of a
feature can depend on the regime in which it was found.
\end{abstract}

\tableofcontents

% Each section lives in its own file in sections/.
\section{Introduction}
\label{sec:introduction}
%\draftsource{\href{file:///home/simone/Dropbox/eScience_projects/Mechanistic-Interpretability/internal_projects/project_4/README.md\#summary}{README: Summary}}
% --- Why look inside a model ---------------------------------------------
Neural networks have become one of the most widely used tools in computing.
They recognise images, translate and generate text and, increasingly, support
scientific work~\cite{lecun2015deep}. Unlike conventional software, their behaviour is not specified
by explicit rules but learned from data: during training, a large number of
parameters is adjusted until the network reproduces the examples it is shown.
The knowledge acquired in this way is distributed across these parameters and
the intermediate representations they produce, and it is not directly
accessible to the user. High predictive accuracy therefore says little about the
mechanism behind a prediction. In particular, it does not reveal whether the
network has captured the underlying structure of the problem or is exploiting
correlations that happen to hold in the training data.

This distinction has practical consequences. A model can score well on a test set
while relying on cues that have little to do with the task, a failure known as
shortcut learning or the ``Clever Hans'' effect~\cite{lapuschkin2019unmasking,geirhos2020shortcut}.
Such a model may break down as soon as conditions change, and nothing in its
error metrics warns us in advance. In science there is a second reason to look
inside: if a network has learned a useful description of a system, that
description might itself teach us something, provided we are able to read
it~\cite{toms2020physically}.

% --- XAI ----------------------------------------------------------------
The research field that tries to make machine-learning models understandable is called explainable artificial intelligence
(XAI)~\cite{arrieta2020explainable}. Many widely used XAI methods are
post hoc and input-centred: they take a trained model and
ask which parts of the input were most responsible for a particular output.
Well-known examples are saliency maps~\cite{simonyan2013deep}, which highlight
the pixels to which a prediction is most sensitive; local interpretable
model-agnostic explanations (LIME)~\cite{ribeiro2016why},
which fits a simple, interpretable model around a single example; and
Shapley additive explanations (SHAP)~\cite{lundberg2017unified}, which distributes a prediction among the input
variables using ideas from cooperative game theory. These tools
are useful, but they describe the relation between inputs and outputs and leave
everything in between unexamined. 

% --- Mechanistic interpretability -----------------------------------------
\emph{Mechanistic interpretability} is a more recent branch of XAI that takes
the complementary route~\cite{bereska2024mechanistic}. Rather
than treating the model as a black box, it analyses the model's internal
activations and weights with the aim of reverse-engineering the computation the
network performs~\cite{olah2020zoom,nanda2023progress}. The basic
units of this analysis are
\emph{features}, the concepts a network represents internally, and
\emph{circuits}, the ways in which features are combined from one layer to the
next to produce the output~\cite{olah2020zoom}. In this paper we focus on
features. Identifying the features a model represents, and testing how they
influence its predictions, yields an explanation expressed in terms of the
model's internal representations rather than one inferred from its
input--output behaviour.

A natural first guess is that each neuron of a network corresponds to one
feature. In practice this is rarely true. Individual neurons are often
\emph{polysemantic}: the same neuron responds to several unrelated
things~\cite{olah2020zoom}. A proposed explanation is
\emph{superposition}~\cite{elhage2022toy}. When a network
needs to represent more features than it has neurons, it can store them as
directions in its activation space that are not aligned with any single neuron
and that partly overlap. This is an efficient use of space, as long as only a
few features are active at the same time, but it means that inspecting neurons
one by one gives an incomplete and often misleading picture of what the network
represents.

% --- Sparse autoencoders --------------------------------------------------
Sparse autoencoders (SAEs) have been proposed as a practical tool for
disentangling features that are stored in
superposition~\cite{cunningham2023sparse,bricken2023monosemanticity}.
An SAE is a second,
separate network trained to reconstruct the activations of one layer of the
model under study. Its hidden layer is typically wider than the layer it reads,
but only a few of its units may be active for any given input. This sparsity
pushes each unit to capture one recurring pattern in the activations, so that
the SAE learns a dictionary of candidate features, each associated with a
direction in the original activation space. Sparsity can be imposed with an
$L_1$ penalty or, as in this work, by keeping only the $k$ largest activations,
which gives a TopK SAE~\cite{makhzani2014ksparse,gao2025scaling}.

% --- This paper ------------------------------------------------------------
In this paper we use the Gray--Scott model as a test case to show, step by
step, a set of technical tools for a feature study with SAEs.

The Gray--Scott model~\cite{gray1984autocatalytic,pearson1993complex} is a
reaction--diffusion system of two chemical species. In the regime considered
here, a population of spots moves, splits, merges and disappears, and the
pattern never settles. This makes it a controlled yet non-trivial test case, in
which physical quantities can be computed exactly and compared with the
network's internal representations. We train a convolutional neural network to
predict the state of the system 100 simulation steps ahead, and then train a
TopK SAE on the activations of its last internal layer, without access to any
physical information. All code is publicly available~\cite{saegrayscott}.

% --- Roadmap ----------------------------------------------------------------
The paper is organised as follows. In Section~\ref{sec:system} we introduce the
Gray--Scott system and the regime we chose, and in Section~\ref{sec:model} we
describe the emulator and how well it predicts. In Section~\ref{sec:sae} we
present the SAE. In Section~\ref{sec:features-physical} we relate SAE features
to physical quantities by observation alone, including the splitting of spots.
In Section~\ref{sec:attribution} we decompose predictions into feature
contributions, in Section~\ref{sec:steering} we test features causally by
steering them, and in Section~\ref{sec:stick} we train a second emulator on
two regimes and test whether a feature for elongated shapes can be transferred
from one regime to another.

\section{The Gray--Scott system}
\label{sec:system}
%\draftsource{\href{file:///home/simone/Dropbox/eScience_projects/Mechanistic-Interpretability/internal_projects/project_4/README.md\#1-the-system}{README \S1: The system}}
%\draftsource{\href{file:///home/simone/Dropbox/eScience_projects/Mechanistic-Interpretability/internal_projects/project_4/README.md\#11-gray-scott}{README \S1.1: Gray-Scott} and \href{file:///home/simone/Dropbox/eScience_projects/Mechanistic-Interpretability/internal_projects/project_4/README.md\#13-the-regime-and-why-these-parameters}{README \S1.3: The regime, and why these parameters}}
SAEs can be trained on the activations of any neural network.
Since the aim of this paper is to illustrate the techniques, we chose a system
that makes the results easy to check. The Gray--Scott model, which has also been
used as a test case for machine learning~\cite{scholz2021exploring,bakker2026agnostic},
is a convenient
choice for two reasons: its dynamics are rich enough that predicting them is
not trivial, and its equations are known, so the features found by the SAE can
be compared with quantities computed exactly from the simulation. In this
section we introduce the equations and the parameter regime we use.

\begin{figure}[t]
  \centering
  \includegraphics[width=\textwidth]{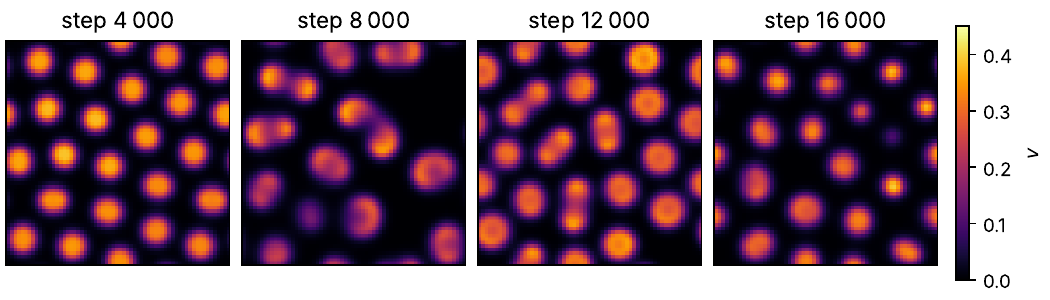}
  \caption{The field $v$ of the Gray--Scott system at $F = 0.022$,
    $k = 0.059$ on a $64 \times 64$ periodic grid, shown at four moments 4000
    steps apart (steps counted after an initial transient of 2000 steps).
    Spots move, split, merge and disappear, and the pattern never settles.}
  \label{fig:system}
\end{figure}

The Gray--Scott model describes two chemical species, $U$ and $V$, that react
through $U + 2V \rightarrow 3V$ and $V \rightarrow P$, where $P$ is an inert
product~\cite{gray1984autocatalytic,pearson1993complex}. Their concentrations
$u(\mathbf{x},t)$ and $v(\mathbf{x},t)$ evolve according to
\begin{equation}
  \begin{aligned}
    \frac{\partial u}{\partial t} &= D_u \nabla^2 u - u v^2 + F\,(1-u), \\
    \frac{\partial v}{\partial t} &= D_v \nabla^2 v + u v^2 - (F+k)\,v .
  \end{aligned}
  \label{eq:gray-scott}
\end{equation}
Here $u v^2$ is the autocatalytic reaction that consumes $u$ and produces $v$,
$F(1-u)$ is the feed that replenishes $u$ towards $u = 1$, and $-(F+k)v$ is
the removal of $v$ by the same flow and by decay into the inert product.
Diffusion couples neighbouring cells; we use $D_u = 0.16$ and $D_v = 0.08$, so
that $u$ diffuses twice as fast as $v$, the standard ratio for this
model~\cite{pearson1993complex}.

We integrate Eq.~\eqref{eq:gray-scott} on a $64 \times 64$ grid with periodic
boundary conditions and unit grid spacing, using a five-point stencil for the
Laplacian and an explicit Euler scheme with time step $\Delta t = 1$. This
scheme is stable because $D_u \Delta t / \Delta x^2 = 0.16$ is below the limit
of $0.25$. In what follows, one \emph{step} refers to one such Euler update.

The feed rate $F$ and the decay rate $k$ determine the qualitative behaviour of
the system~\cite{pearson1993complex}. We use $F = 0.022$ and $k = 0.059$, where
the system settles into a population of separate, roughly circular spots about
10 cells apart that move, split, merge and disappear
(Fig.~\ref{fig:system}). The number of spots keeps fluctuating, from about 20
to more than 40 in the runs we performed, and the pattern never becomes
stationary. This is an important property for our purpose. If the pattern were
frozen, predicting the next state would reduce to copying the current one, and
there would be little for the network to learn.

\section{The emulator}
\label{sec:model}
%\draftsource{\href{file:///home/simone/Dropbox/eScience_projects/Mechanistic-Interpretability/internal_projects/project_4/README.md\#3-the-emulator}{README \S3: The emulator}}
The network we want to interpret is an \emph{emulator}, a neural network trained
to reproduce the Gray--Scott simulation over a fixed time interval. In this
section we describe the prediction task, the architecture of the network, and how
accurately it reproduces the dynamics, both for a single prediction and when it
runs on its own for many predictions in a row. The complete settings of the
data, the training and the evaluation are given in Appendix~\ref{app:emulator}.

\subsection{Prediction task and data}
\label{sec:model-task}
%\draftsource{\href{file:///home/simone/Dropbox/eScience_projects/Mechanistic-Interpretability/internal_projects/project_4/README.md\#2-the-task-and-the-data}{README \S2: The task and the data}}
The emulator receives two snapshots of the fields $(u, v)$ on the whole grid,
taken 100 steps apart, and predicts the state 100 steps after the second one.
One call of the emulator therefore replaces 100 steps of the simulation. We
chose this interval so that a single prediction is not trivial, since within
100 steps spots can move, deform, split or disappear. The second snapshot gives
the network information about how the pattern is changing.

The data used to train and evaluate the emulator come from a single long
simulation with the parameters of Section~\ref{sec:system}, recorded every 100
steps. The sequence of snapshots is divided in
time into three consecutive blocks, used for training, validation and testing,
with a gap between blocks so that no test example is adjacent to a training
example. Before training, $u$ and $v$ are each standardised with a
single mean and standard deviation computed on the training data.

\subsection{Architecture}
\label{sec:model-architecture}
%\draftsource{\href{file:///home/simone/Dropbox/eScience_projects/Mechanistic-Interpretability/internal_projects/project_4/README.md\#31-architecture}{README \S3.1: Architecture}}
The emulator is a fully convolutional network with three parts, shown in
Fig.~\ref{fig:architecture} in Appendix~\ref{app:emulator}.

First, an embedding layer maps the four input values of each cell, $u$ and $v$
at the two consecutive input times, to a vector of 32 numbers, which we call a
\emph{token}. This layer acts on each cell separately, so at this stage a token
contains information about its own cell only.

Second, seven convolutional blocks update the tokens. In each block, a
convolution with a $3 \times 3$ kernel combines every token with the tokens of
eight neighbouring cells at distance $d$, with $d = 1, 2, 4, 8, 4, 2$ and $1$
in the seven blocks. The kernel is dilated~\cite{yu2016multiscale}, so a block
combines distant cells with the same number of parameters as an ordinary
$3 \times 3$ convolution. At the edges of the grid, the missing neighbours are
taken from the opposite side (circular padding), which reproduces the periodic
boundary conditions so that every cell is treated in the same way. Besides the
convolution, each block normalises the tokens, applies a nonlinearity and a
second linear map acting on each cell separately, and adds the result to its
input. The operations are listed in full in Appendix~\ref{app:emulator}. These
residual connections make deep networks easier to train~\cite{he2016deep}, and
the number of blocks and the sequence of dilations were chosen for this
problem.

Third, an output layer converts each token into a predicted change of $u$ and
$v$, which is added to the most recent input state. The network therefore
learns how the state changes over 100 steps. It is trained by minimising the
mean squared error of a single prediction.

The SAE of Section~\ref{sec:sae} analyses the tokens produced by
the last convolutional block. Since the grid has $64 \times 64$ cells, this
layer contains 4096 tokens, and each input example therefore provides 4096
data points for the SAE.

\subsection{Accuracy}
\label{sec:model-accuracy}
%\draftsource{\href{file:///home/simone/Dropbox/eScience_projects/Mechanistic-Interpretability/internal_projects/project_4/README.md\#32-one-call}{README \S3.2: One call}}
%\draftsource{\href{file:///home/simone/Dropbox/eScience_projects/Mechanistic-Interpretability/internal_projects/project_4/README.md\#33-run-on-its-own}{README \S3.3: Run on its own}}
We measure errors with the root-mean-square error (RMSE) of the standardised
fields, on which predicting the average field everywhere gives an error of 1.
For a single call on the test data, the emulator reaches an RMSE of $0.040$,
while simply repeating the most recent input gives $0.52$. The emulator
therefore predicts how the pattern changes, rather than copying its input.

We also run the emulator on its own for ten calls, feeding each prediction back
as the next input. We call this a \emph{free rollout}, and it is also how the
emulator is used in Section~\ref{sec:steering}. Starting from 16 states of the
validation data, the error grows to $0.68$ after ten calls, as small
differences accumulate, and individual spots are no longer matched exactly.
The pattern as a whole, however, stays realistic. After ten calls, spots cover
$11.9\%$ of the grid in the emulator and $12.0\%$ in the simulation, with on
average $31.5$ and $31.0$ spots, respectively.

\section{Sparse autoencoder}
\label{sec:sae}
%\draftsource{\href{file:///home/simone/Dropbox/eScience_projects/Mechanistic-Interpretability/internal_projects/project_4/README.md\#4-the-sparse-autoencoder}{README \S4: The sparse autoencoder}}
We now train an SAE on the tokens produced by the last
convolutional block of the emulator. The SAE is
not given the position of the cell, the equations of the system, or the future
state, so any relation between its features and the physics has to be found in
the activations themselves. The complete settings are given in Appendix~\ref{app:sae}.

\subsection{From tokens to features}
\label{sec:sae-method}
\begin{figure}[t]
  \centering
  \includegraphics[width=\textwidth]{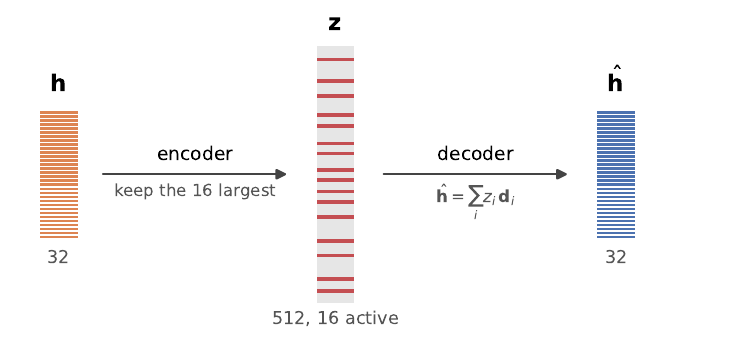}
  \caption{The SAE. The token $\mathbf{h}$ of one cell (32
    numbers) is mapped to 512 feature activations $\mathbf{z}$, of which only the
    16 largest are kept (red). The decoder rebuilds the token as the sum of the
    directions $\mathbf{d}_i$ of the active features, weighted by their
    activations $z_i$. The positions of the active features are illustrative.}
  \label{fig:sae}
\end{figure}

Let $\mathbf{h} \in \mathbb{R}^{32}$ be the token of one cell. The encoder of
the SAE computes 512 scores,
\begin{equation}
  \mathbf{a} = \mathrm{ReLU}\left( W_e \mathbf{h} + \mathbf{b}_e \right),
  \label{eq:sae-encoder}
\end{equation}
where $W_e$ is a $512 \times 32$ matrix, $\mathbf{b}_e$ a vector of 512
numbers, and the rectified linear unit (ReLU) sets negative scores to zero.
Only the 16 largest scores are kept, and the other 496 are set to
zero. This gives the vector of feature activations $\mathbf{z}$, of which at
most 16 entries are nonzero. This step imposes the sparsity of the SAE, since
every token must be described by a small fraction of the 512 available
features. Selecting the $k$ largest activations in this way is known as a TopK
SAE~\cite{makhzani2014ksparse,gao2025scaling}. The decoder then rebuilds the
token as a weighted sum of directions,
\begin{equation}
  \hat{\mathbf{h}} = \sum_{i=1}^{512} z_i \, \mathbf{d}_i ,
  \label{eq:sae-decoder}
\end{equation}
where each $\mathbf{d}_i \in \mathbb{R}^{32}$ is a learned direction of unit
length. The SAE is trained to make $\hat{\mathbf{h}}$ as close as possible to
$\mathbf{h}$, by minimising the mean squared difference between the two
(Fig.~\ref{fig:sae}).

Each index $i$ defines a \emph{feature}, the pair formed by the direction
$\mathbf{d}_i$ and the activation $z_i$, which says how strongly that direction
is present in a given token. Because at most 16 of the 512 features can be
active at once, the SAE has to describe each token with a small number of
directions, and a direction is only useful if it captures a pattern that
recurs across many tokens. This is the mechanism, introduced in
Section~\ref{sec:introduction}, by which sparsity can separate features that
the network stores in superposition. The dictionary is much larger than the
token itself, 512 directions for 32 numbers, and Eq.~\eqref{eq:sae-decoder}
expresses every token as a sum of a few of them.

\subsection{Training and reconstruction}
\label{sec:sae-training}
To obtain training data for the SAE, we run the emulator on training and
validation examples of its data and record the token of every cell, treating
each token as an independent sample. The number of examples and tokens is
given in Appendix~\ref{app:sae}.

We measure the quality of the reconstruction with the fraction of the token
variance that the SAE reproduces,
\begin{equation}
  R = 1 - \frac{\text{mean squared error of } \hat{\mathbf{h}}}
               {\text{mean variance of the components of } \mathbf{h}} .
  \label{eq:sae-score}
\end{equation}
A score of 1 means a perfect reconstruction, and a score of 0 means that the SAE
does no better than replacing every token with the average token. The trained
SAE reaches $R = 0.989$ on the training tokens and $R = 0.988$ on the validation
tokens, so a sum of 16 features retains almost all of the variation in the
tokens. A high score is a necessary condition for interpreting the features, but
not a sufficient one. It shows that the features describe the layer
faithfully, not that they correspond to anything physically meaningful, which is
the question we address in the following sections. More details on the
training of the SAE are given in Appendix~\ref{app:sae}.

Although a token has 32 numbers, a principal component analysis (PCA) shows
that its variance lies mostly in far fewer dimensions
(Appendix~\ref{app:sae}). The SAE is deliberately overcomplete: the network
may store more features than it has dimensions in superposition, so many of
the 512 directions partly overlap, and two similar directions can still be
distinct if they are active in different tokens.

\subsection{Feature statistics}
\label{sec:sae-statistics}
\begin{figure}[t]
  \centering
  \includegraphics[width=0.6\textwidth]{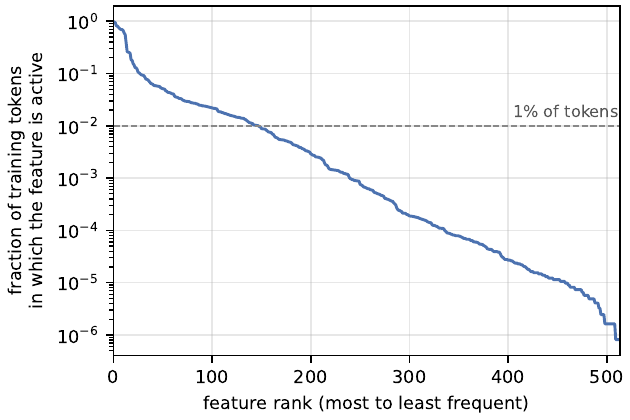}
  \caption{Firing rate of the 512 features on the training tokens, sorted from
    the most to the least frequent, on a logarithmic scale. The dashed line
    marks a firing rate of 1\%.}
  \label{fig:sae-firing}
\end{figure}

In the trained SAE, every token has exactly 16 active features. How often each
individual feature is active, however, varies enormously
(Fig.~\ref{fig:sae-firing}). We call the fraction of training tokens in which a
feature is active its \emph{firing rate}. A small group of features is active
almost everywhere, while most features are rare (Appendix~\ref{app:sae}).

These statistics do not yet say what the features mean, but they shape how they
can be studied. A feature that is active in most cells is likely to describe a
property shared by most of the grid, while a rare feature describes a situation
that occurs in few tokens. This situation is not necessarily a rare physical
event, since it can also be a particular combination of common conditions.

\section{Relating features to physical quantities}
\label{sec:features-physical}
%\draftsource{\href{file:///home/simone/Dropbox/eScience_projects/Mechanistic-Interpretability/internal_projects/project_4/README.md}{README \S5: Exploring the features}}
The SAE describes each token with 512 features whose meaning is not known in
advance. In an \emph{observational} study we record the features as the
emulator runs and compare them with quantities computed from the simulation~\cite{king2025leveraging,macmillan2025graphcast,rosenfeld2026sparse};
this screens all 512 features at once and reveals associations, but cannot tell
whether the emulator uses a feature to make its prediction. In an
\emph{interventional} study we change the features and observe how the
prediction changes. In this section we carry out the observational study. We
use the emulator and the SAE exactly as trained, and compare the features with
physical quantities computed from the simulation. We then go further in the
next two sections. In Section~\ref{sec:attribution} we decompose each prediction into the
contributions of the features, still without modifying the emulator, and in
Section~\ref{sec:steering} we intervene on the features.

\subsection{Physical quantities}
\label{sec:quantities}
Since the SAE describes one token per cell, we compare it with quantities that
are also defined per cell, at the current time $t$ of the input
(Table~\ref{tab:quantities}). They cover the local state, the terms of
Eq.~\eqref{eq:gray-scott}, the spatial structure of the field $v$ around the
cell, the arrangement of the spots, and the change of $v$ in time. Spot centres
are found with the spot count of Appendix~\ref{app:emulator-evaluation}. As a
control we add the mean
of $v$ over the whole grid, which is the same for every cell of a snapshot and
which a token, seeing only its neighbourhood, should not be able to measure.

\begin{table}[t]
  \centering
  \caption{Physical quantities compared with the SAE features. All are
    computed for each cell $(i, j)$, with $i$ the row and $j$ the column, on the
    periodic grid. }
  \label{tab:quantities}
  \begin{tabular}{ll}
    \hline
    Quantity & Definition \\
    \hline
    Local fields & $u$, $v$ \\
    Reaction & $uv^2$ \\
    Reaction minus removal & $uv^2 - (F + k)v$ \\
    Laplacian of $v$ & five-point formula, as in the simulation \\
    Horizontal gradient of $v$ & $(v_{i,j+1} - v_{i,j-1})/2$ \\
    Vertical gradient of $v$ & $(v_{i+1,j} - v_{i-1,j})/2$ \\
    Gradient magnitude & length of the gradient vector \\
    Patch mean & mean of $v$ over the $11 \times 11$ cells around the cell \\
    Spot coverage & fraction of those $11 \times 11$ cells with $v > 0.25$ \\
    Distance to spots & distance to the nearest and second-nearest spot centre \\
    Past change & $v(t) - v(t - 100)$ \\
    Future change & $v(t + 100) - v(t)$, from the simulation \\
    Grid mean (control) & mean of $v$ over the whole grid \\
    \hline
  \end{tabular}
\end{table}

\subsection{Which quantities can be read from the features}
\label{sec:physical-probes}
%\draftsource{\href{file:///home/simone/Dropbox/eScience_projects/Mechanistic-Interpretability/internal_projects/project_4/README.md\#52-exploring-features-with-physical-questions}{README \S5.2: Exploring features with physical questions}}
A simple way to test whether a quantity is represented in a layer is a
\emph{linear probe}~\cite{alain2016understanding}, a linear regression that
predicts the quantity from the activations of the layer. For a quantity $y$,
such as one in Table~\ref{tab:quantities}, each cell of a snapshot provides one
data point. Its inputs are $n$ activations $x_1, \dots, x_n$ of the same cell,
obtained by passing the snapshot through the emulator and, where needed, the
SAE. The probe computes
\begin{equation}
  \hat{y} = c + \sum_{j=1}^{n} w_j x_j ,
  \label{eq:probe}
\end{equation}
with intercept $c$ and weights $w_j$ chosen by least squares over all cells of
the fitting data, separately for each quantity. The emulator and the SAE are
not modified. If a probe predicts $y$ accurately, the quantity can be read
from the layer with a single linear operation, which is also what the next
layer of a network can do.

For every quantity in Table~\ref{tab:quantities} we fit three probes, which
differ only in their inputs. The first uses the 512 feature activations
$\mathbf{z}$. The second uses the 32 values of the token $\mathbf{h}$, which is
also the input of the SAE. This probe serves as a reference, because it shows
how much of the quantity is already linearly available in the layer of the
emulator. Comparing the first two probes therefore tells whether the SAE
preserves this information and whether it makes it easier to read. The third
probe uses a single feature, so that $\hat{y} = c + w z_i$, where the feature
$i$ is the one that gives the best prediction on the fitting data. It shows
whether one feature alone carries most of the quantity.

The probes are fitted on validation states of the long simulation and tested
on three new simulations with different random seeds and initial disc
placements. We score a probe with the coefficient of determination,
\begin{equation}
  R^2 = 1 - \frac{\sum (y - \hat{y})^2}{\sum (y - \bar{y})^2} ,
  \label{eq:r2}
\end{equation}
where $y$ is the quantity, $\hat{y}$ its prediction by the probe, $\bar{y}$ the
mean of $y$, and the sums run over all cells of the three test simulations. A
score of 1 is a perfect prediction, and 0 is no better than predicting the
mean everywhere. More details on the fitting are given in Appendix~\ref{app:probes}.

Figure~\ref{fig:probes} shows the results. With all 512 features, the local
fields $u$ and $v$ and the reaction term $uv^2$ are recovered almost
perfectly, with $R^2 \geq 0.986$. The change of $v$ over the next 100 simulation
steps, which is what the emulator has to predict, is recovered with $R^2 =
0.978$. This is expected, since the token we analyse feeds directly into the
output layer of the emulator. The probes are also informative where they fail.
The grid mean is poorly recovered ($R^2 = 0.43$), as expected from the
architecture, since a token only sees cells within its receptive field of 22
cells, while the grid is 64 cells wide.

\begin{figure}[!h]
  \centering
  \includegraphics[width=0.8\textwidth]{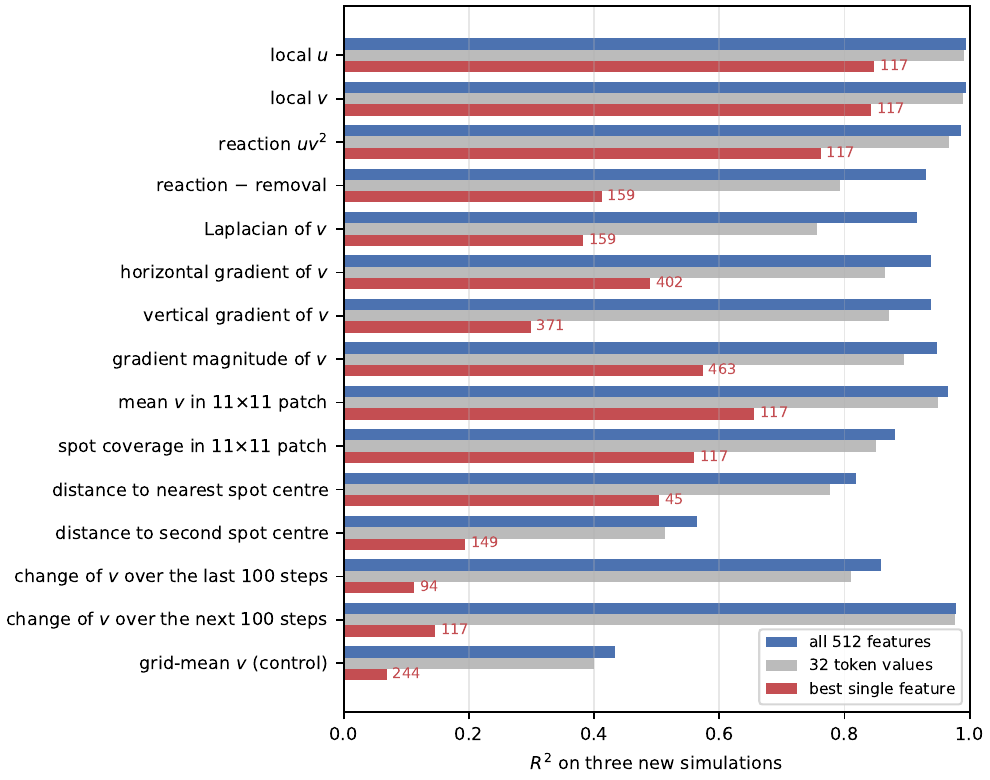}
  \caption{Linear probes of the quantities of Table~\ref{tab:quantities},
    tested on three new simulations. For each quantity, the bars give the
    $R^2$ of a linear regression from all 512 features (blue), from the 32
    token values (grey), and from the best single feature (red), whose number
    is written next to the bar.}
  \label{fig:probes}
\end{figure}

The single-feature probes show how this information is distributed. One
feature, number 117, is the best single predictor of six of the fifteen
quantities, and it alone predicts $u$ and $v$ with $R^2 \approx 0.85$. This
does not mean that feature 117 encodes six different things. The quantities
of Table~\ref{tab:quantities} are not independent of each other, since many of
them are computed from the same field $v$ and vary together across the grid.
For the spatial derivatives, the best single feature
reaches only $R^2$ between 0.30 and 0.57, well below the 512-feature probe,
so these quantities are spread over several features. The single feature
selected for a quantity is therefore a candidate for further study, not an
identification.

\begin{figure}[!h]
  \centering
  \includegraphics[width=\textwidth]{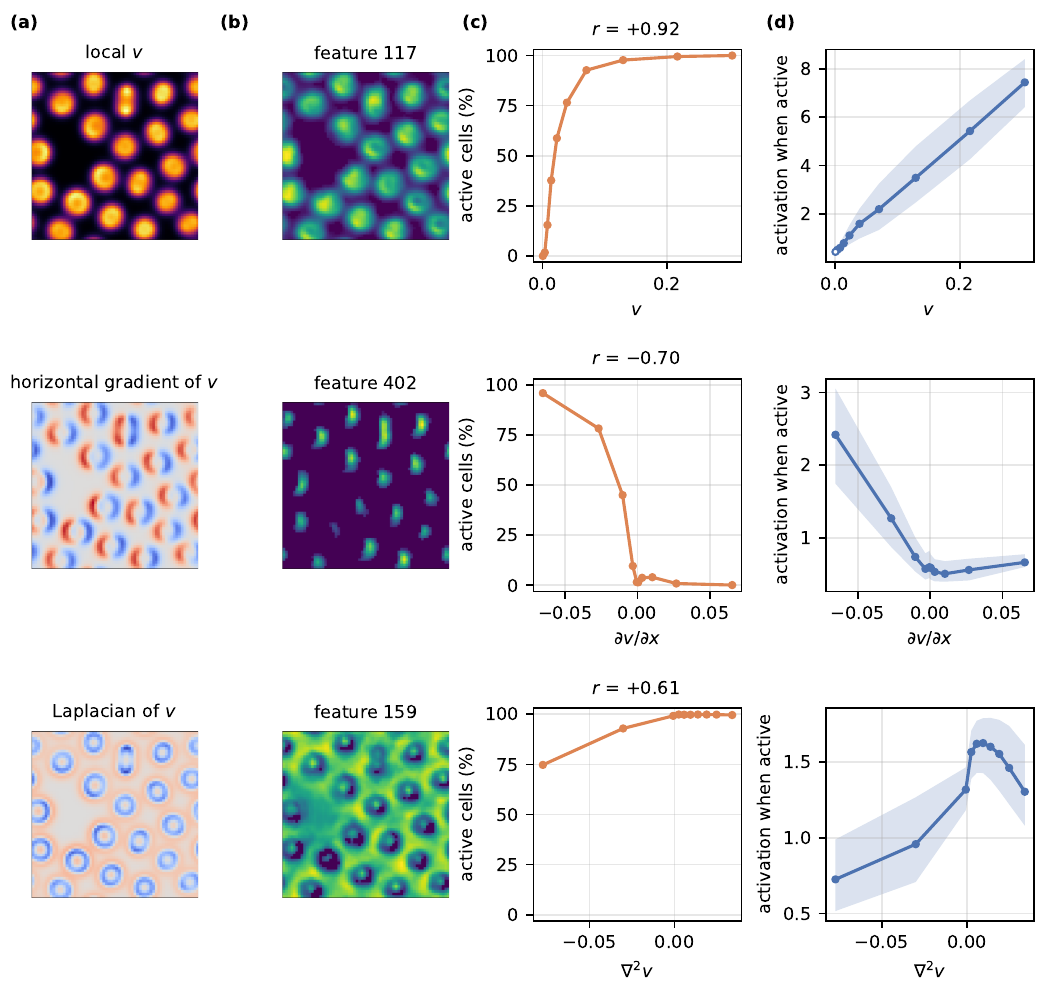}
  \caption{Three features and the quantity with which each is most
    associated. (a)~The quantity and (b)~the feature activation in validation
    state 180. (c)~Percentage of active cells and (d)~median activation of the
    active cells, with the band covering the middle 50\%, in ten groups of
    cells sorted by the quantity. Open markers are groups with fewer than 30
    active cells. $r$ is the Pearson correlation over all cells, including
    those where the feature is not active. How the figure is made is
    explained in Appendix~\ref{app:probes}.}
  \label{fig:profiles}
\end{figure}

\subsection{How individual features respond}
\label{sec:feature-response}
%\draftsource{\href{file:///home/simone/Dropbox/eScience_projects/Mechanistic-Interpretability/internal_projects/project_4/FEATURE_STUDY.md}{FEATURE\_STUDY.md}}
The probes point to a few features that are strongly associated with a
specific quantity. We now study these features in more detail, to see how
they respond to the quantity over its whole range. Figure~\ref{fig:profiles}
shows three examples, one per row (the layout is explained in
Appendix~\ref{app:probes}). Separating how often a feature is active from how strong it is when
active matters for an SAE, since a feature can respond by switching on and
off, by changing its strength, or both.

Feature 117 (first row) is the clearest case. It is almost never active
where $v$ is close to zero, active in more than 90\% of the cells with $v$
above 0.05, and its strength grows steadily with $v$. Its map
reproduces the spots, and its correlation with $v$ is $r = 0.92$. Feature 402
(second row) is active almost only where the horizontal gradient of $v$ is
negative, in 96\% of the cells of the most negative group and in less than
5\% of the cells of every group with a positive gradient. Its map shows a
crescent on the right-hand edge of every spot, where $v$ decreases from left
to right. Since a feature activation cannot be negative, a single feature
cannot follow a quantity of both signs, and feature 402 covers only half of
it. Feature 159 (third row) shows that a high correlation is not the same as
a measurement. It is active in almost every cell, and its correlation with
the Laplacian of $v$ is $r = 0.61$, but its strength peaks at small positive
values of the Laplacian, just outside the spots, and decreases on both
sides. It is related to the Laplacian, but it is not a Laplacian meter.

The other features selected by the probes behave in a similar way; they
respond to the quantity over only part of its range, or together with other
properties. Four more of them are described in Appendix~\ref{app:probes}.

\subsection{Features around spot division}
\label{sec:division}
\begin{figure}[t]
  \centering
  \includegraphics[width=0.85\textwidth]{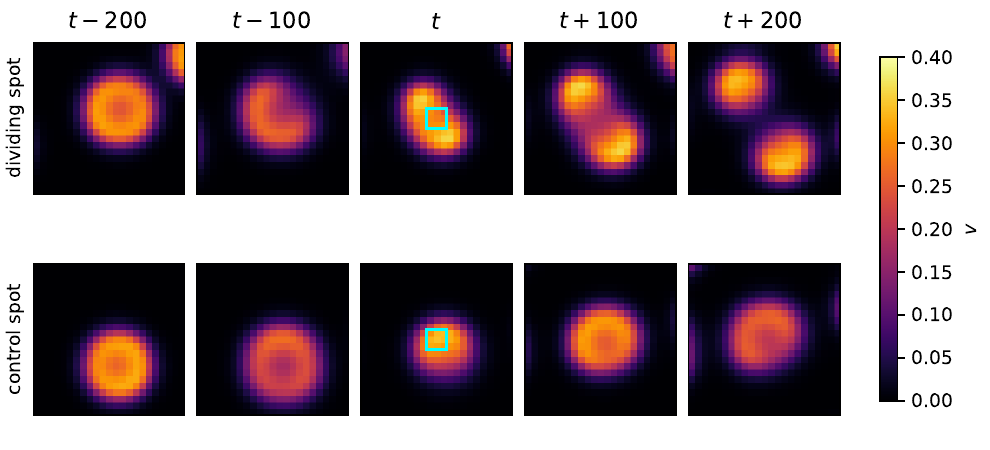}
  \caption{A detected division (top) and its control spot (bottom), in one
    of the new simulations, at five recorded times 100 steps apart. Each panel
    shows the field $v$ in a $23 \times 23$ region of the $64 \times 64$ grid.
    At time $t$, the cyan squares mark the waist of the dividing spot and the
    centre of the control, the two regions compared in
    Table~\ref{tab:division} of Appendix~\ref{app:division}.}
  \label{fig:division-example}
\end{figure}

%\draftsource{\href{file:///home/simone/Dropbox/eScience_projects/Mechanistic-Interpretability/internal_projects/project_4/DIVISION_STUDY.md}{DIVISION\_STUDY.md}}
The studies above compare the features with quantities that are defined in
every cell at every time, and treat all cells alike. The dynamics of the
pattern, however, is shaped by specific events that happen at specific places
on the grid. The most typical of these in the Gray--Scott system is the
division of a spot, which stretches and splits into two
(Fig.~\ref{fig:division-example}, top). At any given time it involves only a
few cells of the grid. We therefore asked whether some features are associated
with spots that are about to split, and in particular with the cells where the
split takes place.

We detected divisions in new simulations with the same parameters and
different random seeds. A division is a spot that splits into two spots that
persist afterwards, and we call $t$ the last recorded time before the split.
At that time the spot has two maxima of $v$ joined by a narrower neck. We call
\emph{waist} the cell with the lowest $v$ on the line between the two maxima,
together with its eight neighbours (Fig.~\ref{fig:division-example}, top, cyan
square). Each dividing spot is paired with a control spot of similar size in
the same snapshot that does not split in the following 300 steps; features are
selected on half the simulations and reported on the other half
(Appendix~\ref{app:division}).

\begin{figure}[t]
  \centering
  \includegraphics[width=\textwidth]{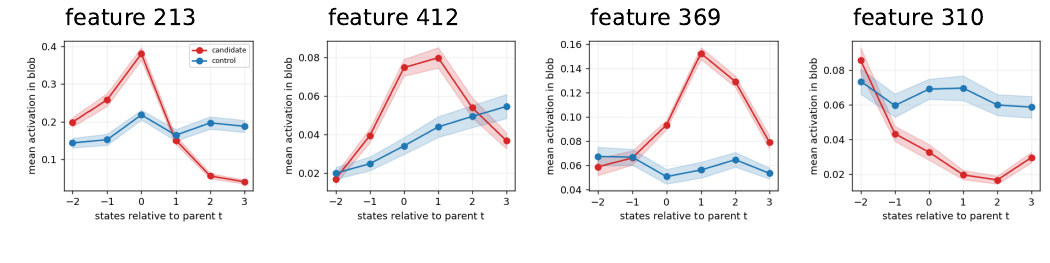}
  \caption{Mean activation of four features over a dividing spot (red) and its
    control (blue), from two recorded states before to three after time $t$
    (one state is 100 steps), averaged over 86 pairs in three new simulations.
    The bands show the standard error over pairs, which are not independent.}
  \label{fig:division-timecourse}
\end{figure}

We first compare whole spots over time. Figure~\ref{fig:division-timecourse}
shows four of the features with the highest or lowest scores. Feature 213
rises as the spot stretches, is highest at $t$, and drops once the spot has
split; at $t$ it is higher in the dividing spot than in its control in 80\% of
the pairs. Feature 412 is raised from $t$ to $t + 100$, feature 369 peaks just
after the split, and feature 310 decreases. All four features, however, are
also active in the controls, and an average over the whole spot does not show
where in the spot the activity is. The score used to select them is defined
in Appendix~\ref{app:division}.

To locate the activity, we then compare the waist at time $t$ with the centre
of the control, the cell with the highest $v$ and its eight neighbours.
Features 213, 474, 403, 384 and 336 are much more often active at the waist
than at a control centre (Table~\ref{tab:division} in
Appendix~\ref{app:division}). Feature 369, instead, is almost never active at
the waist, although it is raised over the whole dividing spot. Whole-spot
averages and local comparisons therefore give complementary information.

In conclusion, the SAE contains features that systematically accompany
division, even though division was never part of its training. Feature 213
is the clearest case. It rises over the whole spot in the steps before the
split and is concentrated at the waist. Features 474, 403, 384 and 336 are
also much more often active at the waist than at a spot centre. These
features are markers of division, and therefore natural candidates for the
interventional studies of the next sections. Observation alone, however,
cannot tell whether they cause the split or whether the emulator needs them
to predict it.

% The former Section 6 (feature relationships) is now part of Section 5.
%\input{sections/feature-relationships-unused}
\section{Feature attribution}
\label{sec:attribution}
%\draftsource{\href{file:///home/simone/Dropbox/eScience_projects/Mechanistic-Interpretability/internal_projects/project_4/README.md\#7-feature-attribution}{README \S7: Feature attribution} and \href{file:///home/simone/Dropbox/eScience_projects/Mechanistic-Interpretability/internal_projects/project_4/ATTRIBUTION_STUDY.md\#1-what-feature-attribution-is}{ATTRIBUTION\_STUDY \S1: What feature attribution is}}
Feature attribution decomposes the prediction of the emulator into the
contributions of the individual features. For a given input, the predicted
change of $v$ in each cell of the grid is written as a sum of one
contribution per feature, which shows which features increase the prediction,
which decrease it, and by how much. As in
Section~\ref{sec:features-physical}, the network is not modified and the
prediction is analysed exactly as the emulator makes it.

\subsection{Contributions of features to a prediction}
\label{sec:attribution-decomposition}
%\draftsource{\href{file:///home/simone/Dropbox/eScience_projects/Mechanistic-Interpretability/internal_projects/project_4/ATTRIBUTION_STUDY.md\#23-the-exact-decomposition}{ATTRIBUTION\_STUDY \S2.3: The exact decomposition}}
An attribution assigns to every feature $f$ a number $c_f$, its
\emph{contribution} to an output $y$. The most important property of an
attribution is completeness~\cite{sundararajan2017axiomatic}, which requires
the contributions, together with a part $c_0$ that does not depend on any
feature, to add up exactly to the output, $y = c_0 + \sum_f c_f$. When the
output is a linear function of the features, $y = b + \sum_f z_f w_f$, with
activations $z_f$ and fixed weights $w_f$, the answer is unique and exact,
$c_f = z_f w_f$ and $c_0 = b$.

Our emulator is close to this case. After the last convolutional block, whose
tokens the SAE reads, the network applies only a layer normalisation and the
output layer, and both act on each cell separately. Writing the token as
$\mathbf{h} = \sum_f z_f \mathbf{d}_f + \mathbf{e}$
(Eq.~\eqref{eq:sae-decoder}) and taking $\sigma$ at its actual value in the
cell, the prediction splits exactly as
\begin{equation}
  \Delta v = \frac{1}{\sigma} \sum_{f=1}^{512} z_f w_f + \epsilon + c_0 ,
  \qquad
  w_f = \sum_{c=1}^{32} k_c \gamma_c \left( d_{f,c} - \bar{d}_f \right) ,
  \label{eq:attribution}
\end{equation}
where $k_c$ and $\gamma_c$ are the output weights and the layer-norm scales,
$\epsilon$ collects the reconstruction error $\mathbf{e}$, and $c_0$ is a
constant independent of the features. The full derivation of
Eq.~\eqref{eq:attribution}, from the layer normalisation and the output layer
to the final decomposition, is given in Appendix~\ref{app:attribution-derivation}.
The sum runs over all 512 features, but only the 16
active ones in the cell contribute, since all other activations are zero. The
contribution of feature $f$ is therefore $c_f = z_f w_f / \sigma$. We call
$w_f$ the \emph{write} of the feature, since it is the change of $v$ that one
unit of the feature writes into the prediction. The write is a single fixed
number per feature, the same in every cell and for every input. A positive
write means that the feature adds $v$, and a negative write that it removes
$v$. What varies from cell to cell is the activation $z_f$, together with
$\sigma$; since $1/\sigma$ is the same for all features of a cell, it does not
change their relative importance within that cell.

Comparing two predictions shows which features make their outputs differ; all
values below are converted to units of $v$.

\subsection{Attribution at the waist of a dividing spot}
\label{sec:attribution-waist}
%\draftsource{\href{file:///home/simone/Dropbox/eScience_projects/Mechanistic-Interpretability/internal_projects/project_4/ATTRIBUTION_STUDY.md\#3-attribution-at-the-waist-of-a-splitting-blob}{ATTRIBUTION\_STUDY \S3: Attribution at the waist of a splitting blob}}
We apply this comparison to the division events of
Section~\ref{sec:division}, using the same simulations and the same two regions,
the waist and the control centre. We first describe a single event in detail,
and then average over all events.

\begin{figure}[t]
  \centering
  \includegraphics[width=\textwidth]{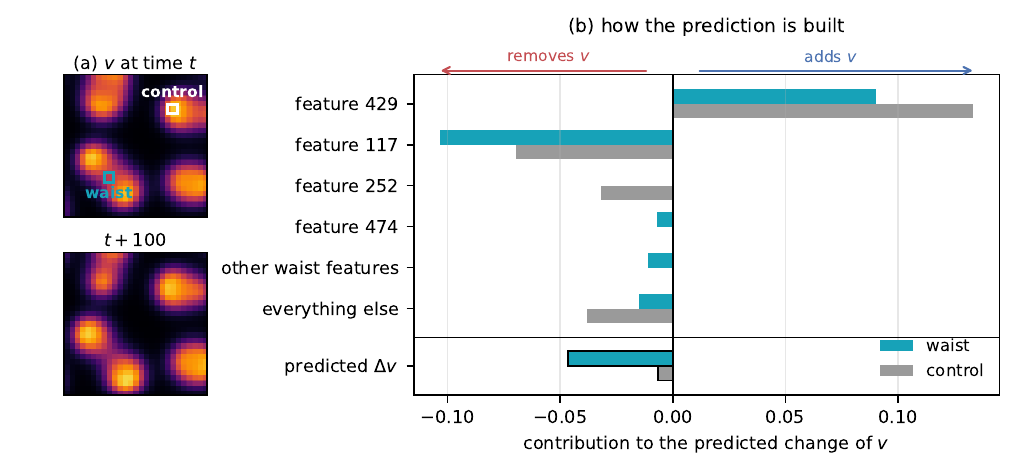}
  \caption{Attribution of the prediction in one division event. (a)~The field
    $v$ at time $t$, with the waist cell of a dividing spot and the centre
    cell of its control, and 100 steps later, when the spot has split.
    (b)~Contributions to the predicted change of $v$ in
    the waist cell and in the control cell. The other waist features are
    403, 336, 213, 307 and 384, and the last row collects all other features,
    the reconstruction error $\epsilon$ and the constant $c_0$. In each cell
    the contributions add up exactly to the prediction of the emulator,
    shown in the bottom row.}
  \label{fig:attribution-example}
\end{figure}

Figure~\ref{fig:attribution-example} shows one event, taken from one of the
selection simulations. In this event, the emulator predicts at the waist that
$v$ decreases by $0.046$ within one call, and at the control centre by only
$0.007$. In both cells the two largest contributions
come from feature 429, which has a positive write and adds $v$, and from
feature 117, which has a negative write and removes $v$. The difference
between the two cells lies in the balance. At the waist, 429 adds less $v$ and
117 removes more than at the control centre, and six features that are active
only at the waist, 474, 403, 336, 213, 307 and 384, remove a little more. Most
of them are markers of division found in Section~\ref{sec:division}. At the
control centre, feature 252 removes $v$ that is not removed at the waist, which
works against the split, but it does not make up for the stronger contribution
of 429.

The same picture holds statistically. Averaged over all 158 division events
of the six simulations, the emulator predicts within one call a decrease of
$v$ of $0.071$ at the waist and of $0.024$ at the control centre, about three
times smaller. Features 429 and 117 make up most of this difference, and the
same features contribute in the same direction in the selection and in the
evaluation simulations.

These results complement those of Section~\ref{sec:division}. Features 117 and
429 are active almost everywhere and could not be distinguished there by how
often they are active, but attribution shows that their strength makes them
the main contributors to the faster loss of $v$ at the waist. The markers of
division found there, 213, 474, 403, 384 and 336, all push the prediction
toward the split, but each contributes only a small part of it. Feature 395,
which has a positive write, is inactive at the waist and therefore does not
add $v$ there.

Attribution identifies the features that compose the predicted split, but not
what the emulator would predict without them. Changing one feature also
changes $\sigma$, and therefore the contributions of all the others, and its
effect can grow or decay over successive calls. In
Section~\ref{sec:steering} we therefore test these features by intervening on
them.

\section{Steering features}
\label{sec:steering}
%\draftsource{\href{file:///home/simone/Dropbox/eScience_projects/Mechanistic-Interpretability/internal_projects/project_4/README.md\#6-steering-features}{README \S6: Steering features} and \href{file:///home/simone/Dropbox/eScience_projects/Mechanistic-Interpretability/internal_projects/project_4/STEERING_STUDY.md}{STEERING\_STUDY.md}}
In Sections~\ref{sec:features-physical} and~\ref{sec:attribution} we analysed
the emulator without modifying it. In this section we change a chosen feature
inside the running emulator and compare the evolution of the pattern with that
of the unchanged emulator. If our interpretation of a
feature is correct, it predicts how the behaviour of the emulator should
change when the feature is changed. If the behaviour changes as predicted,
the interpretation is supported. If it does not, either our interpretation is
incomplete, or the emulator does not rely on the feature for that behaviour,
for example because other features compensate for it.

\subsection{Steering: changing a feature inside the emulator}
\label{sec:steering-method}
%\draftsource{\href{file:///home/simone/Dropbox/eScience_projects/Mechanistic-Interpretability/internal_projects/project_4/STEERING_STUDY.md\#1-what-steering-is}{STEERING\_STUDY \S1: What steering is}}
\emph{Steering} means modifying the internal activations of a trained network
while it runs, in order to change its behaviour in a controlled
way~\cite{turner2023activation}. When the modification is made along the
features of an SAE, a change of the output can be attributed to a single
feature, or to a chosen group of features, whose meaning is known from
previous analyses~\cite{templeton2024scaling}. SAE features have recently been
changed in this way in networks trained on physical problems, such as
physics-informed neural networks and neural quantum
states~\cite{patil2026physsae,qi2026nqs}. In our case, at every call of
the emulator, we take the token $\mathbf{h}$ of every cell right after the
last convolutional block. We
pass it through the SAE encoder, which gives the activation $z_f$ of the
chosen feature $f$. Following Eq.~\eqref{eq:sae-decoder}, the token can be
written as the sum of the contributions of all active features plus the small
part $\mathbf{e}$ that the SAE does not reconstruct,
\begin{equation}
  \mathbf{h} = \sum_{i} z_i \mathbf{d}_i + \mathbf{e} .
  \label{eq:token-split}
\end{equation}
Feature $f$ is therefore only one of the terms that make up $\mathbf{h}$. To
steer it, we multiply its activation by a factor $m$ and leave all other terms
unchanged, which means replacing $z_f \mathbf{d}_f$ by $m z_f \mathbf{d}_f$.
Subtracting the old term and adding the new one gives
\begin{equation}
  \mathbf{h}' = \mathbf{h} - z_f \mathbf{d}_f + m z_f \mathbf{d}_f
  = \mathbf{h} + (m - 1)\, z_f\, \mathbf{d}_f ,
  \label{eq:steering}
\end{equation}
after which the emulator completes the call from $\mathbf{h}'$. With $m = 1$
the token is unchanged, $m = 0$ removes the feature (often called ablation),
$m > 1$ amplifies it and $m < 0$ reverses it. The SAE is used only to find
the direction $\mathbf{d}_f$ and the activation $z_f$; the change is added to
the emulator's own token, so the other features and the error $\mathbf{e}$
are kept exactly as they were. The edit is
applied in every cell, but it only has an effect where the feature is active,
so the emulator itself determines where the change acts. To steer a group of
features, Eq.~\eqref{eq:steering} is applied to each of them with the same
factor.

All steering experiments use the same 32 starting states. They are taken
from the validation block of the long simulation of
Section~\ref{sec:model-task}, evenly spaced in time, about 750
simulation steps apart, so that they show different configurations of the
pattern. From each starting state, the emulator runs on its own for 10 calls,
as in the free rollouts of Section~\ref{sec:model-accuracy}, once unchanged
and once with the feature steered. The two runs from the same starting state
are then compared, and all numbers we report refer to these 10 calls. The
figures follow the run from the first starting state for 12 calls, so that
the effects are easier to see.

\subsection{Moving spots: feature 402}
\label{sec:steering-402}
%\draftsource{\href{file:///home/simone/Dropbox/eScience_projects/Mechanistic-Interpretability/internal_projects/project_4/STEERING_STUDY.md\#2-feature-402-pushing-spots-left-and-right}{STEERING\_STUDY \S2: Feature 402: pushing spots left and right}}
The first feature we steer is 402, because its interpretation leads to a
clear and visible prediction. In Section~\ref{sec:feature-response} we showed
that it is active on the right-hand edge of every spot, and its write is
positive, so it adds $v$ there. If the emulator uses it, amplifying 402 should
make the spots grow on their right side and drift to the right, and reversing
it should make them drift to the left.

\begin{figure}[t]
  \centering
  \includegraphics[width=0.85\textwidth]{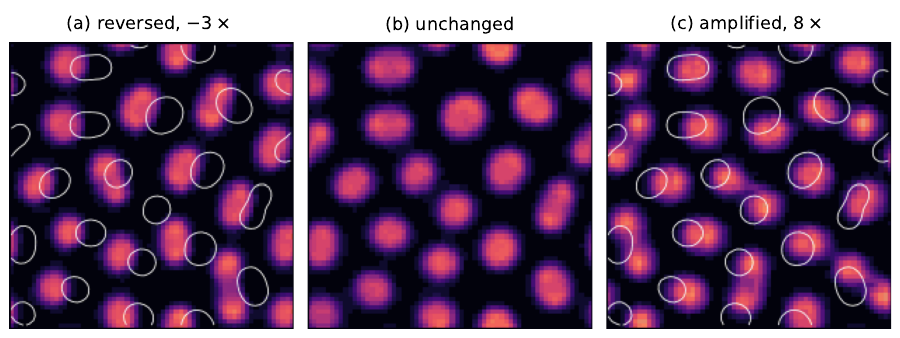}
  \caption{Steering feature 402. The field $v$ after 12 calls from the same
    validation state, with 402 (a)~reversed, (b)~unchanged and
    (c)~amplified. The white outlines mark the spots of the unchanged run.}
  \label{fig:steering-402}
\end{figure}

Steering feature 402 confirms this prediction, as shown in
Fig.~\ref{fig:steering-402}. The figure compares the same starting state
after 12 calls with 402 reversed (left), unchanged (centre) and amplified
(right). To simplify the comparison, the two steered panels also show, as
white outlines, where the spots are in the unchanged run. When 402 is
reversed, the spots lie to the left of these outlines, and when it is
amplified, they lie to the right. The displacement is the clearest effect,
but it is not the only one. Some spots also change shape, so steering 402
affects the dynamics beyond a simple shift.

To quantify the displacement, we measure by how many cells the steered field
$v$ has moved horizontally with respect to the unchanged one, which we find as
the shift at which the two fields match best. Because some runs lose their
pattern at large factors, we report the median over the 32 runs. After 10
calls, the pattern is shifted by 3.7 cells to the left at $m = -3$ and by 2.1
cells to the right at $m = 8$, and the shift grows steadily with $m$ in
between. For factors of larger magnitude it levels off at about 6.5 cells to
the left and 4.6 cells to the right. Removing the feature shifts the pattern
by only 0.7 cells to the left. In the unchanged emulator, 402 therefore gives
a small push to the right, which the rest of the network largely balances.
Feature 402 is therefore not only correlated with the horizontal gradient of
$v$, but acts on the right-hand edges of the spots as expected; its
contribution in the unchanged emulator is small, and a clear displacement
appears only when the feature is amplified or reversed.

\subsection{A marker of division: feature 213}
\label{sec:steering-markers}
%\draftsource{\href{file:///home/simone/Dropbox/eScience_projects/Mechanistic-Interpretability/internal_projects/project_4/STEERING_STUDY.md\#4-feature-213-splitting-blobs-n2}{STEERING\_STUDY \S4: Feature 213}}
In Section~\ref{sec:division}, feature 213 was identified as the clearest
marker of division. If the emulator used this feature to split spots,
removing it should lead to fewer splits and amplifying it to more. When feature 213 is removed, the field evolves
practically as in the unchanged emulator, and spots split at the same
locations and times. Averaged over the 32 runs, the number of splits per call
differs by only 2\% from the unchanged runs, which amounts to about one extra
split every 100 calls, and the numbers of merges and of spots are the same as
without steering. Feature 213 is therefore a marker of division, but not one
of its drivers. Either the emulator splits spots through other features and
213 only reflects that a split is under way, or other features compensate
when it is removed. Our experiments do not distinguish between these two
possibilities.

\subsection{Controlling splitting with the features found by attribution}
\label{sec:steering-waist-group}
%\draftsource{\href{file:///home/simone/Dropbox/eScience_projects/Mechanistic-Interpretability/internal_projects/project_4/ATTRIBUTION_STUDY.md\#4-from-attribution-to-control-steering-the-group}{ATTRIBUTION\_STUDY \S4: From attribution to control}}
Attribution identified the features that make the waist of a spot lose $v$ faster than the
centre of a normal spot (Section~\ref{sec:attribution-waist}). We select
the features that push the prediction toward the split on the selection
simulations and in the same direction in each evaluation simulation, then
remove each alone and exclude those whose removal changes the number of spots
or the covered area by more than 20\%. This leaves seven features, 403, 506,
395, 213, 307, 336 and 384, which we call the \emph{splitting group}
(Appendix~\ref{app:steering-selection}).

\begin{figure}[t]
  \centering
  \includegraphics[width=0.8\textwidth]{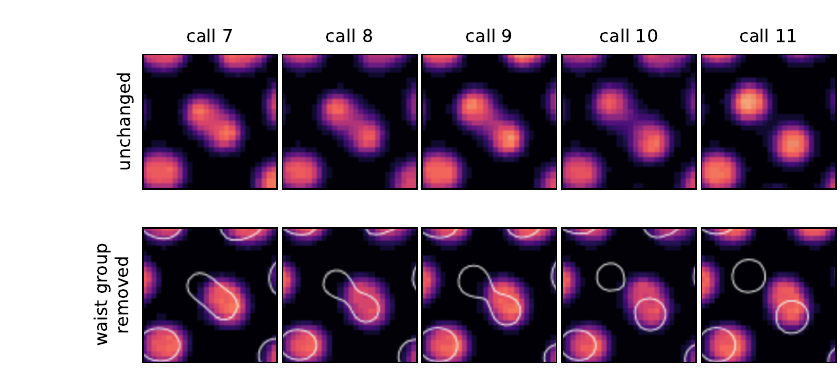}
  \caption{One spot over five consecutive calls, starting from the validation
    state of Fig.~\ref{fig:steering-402}, in the unchanged emulator and with
    the splitting group (features 403, 506, 395, 213, 307, 336 and 384)
    removed. Each panel shows the same $26 \times 26$ region of the grid. The
    white outlines mark the spots of the unchanged run.}
  \label{fig:steering-split-example}
\end{figure}

Steered together, the splitting group controls a large part of the
splitting. Figure~\ref{fig:steering-split-example} shows one spot over five
consecutive calls. In the unchanged emulator (top row), the spot stretches
into two lobes joined by a narrowing neck and splits into two spots at call
11. With the splitting group removed (bottom row), the spot is a single
compact spot throughout and never splits.

Over the 32 runs, removing the splitting group reduces the total number of
splits by a third. Reversing the group with $m = -3$ suppresses
almost all splits ($-88\%$). Doubling the group has the opposite effect, with 49\% more splits in
total.

Removing the group has a much larger effect than attribution at the waist
suggests. Each member of the splitting group contributes only a few percent
of the waist difference, far less than features 429 and 117, but those two
are active almost everywhere and act on the pattern as a whole. Removing
either of them changes the whole pattern, which is why they were excluded from
the group. Removed together, the seven features of the group nonetheless
prevent a third of the splits without changing the number of spots.

The two methods measure different things. Attribution decomposes a single
prediction, in the nine cells of the waist and at the last call before the
split. Steering changes the features in every cell and at every call, and
therefore also captures how they act around the neck and during the calls in
which the neck forms. Within the group, the effect is not shared equally.
Most of it is carried by feature 395, which is active around the waist rather
than at it. A feature with a small attribution at one place and time can thus
still control the dynamics. Attribution is a good way to select candidates,
but only steering shows which of them the emulator relies on.

\section{Transferring a feature between regimes}
\label{sec:stick}
% Separate study with a different, regime-conditioned emulator and SAE.
% Full details are in Appendix~\ref{app:stick}.
%\draftsource{\href{file:///home/simone/Dropbox/eScience_projects/Mechanistic-Interpretability/internal_projects/project_4/new_feature_analysis.md}{new\_feature\_analysis.md}}

The analyses of Sections~\ref{sec:features-physical}--\ref{sec:steering} all
concern one emulator, trained in the single regime of Section~\ref{sec:system},
and one SAE trained on its tokens. A feature found there could still be a
property of that regime rather than of the quantity it seems to measure. In
this section we ask whether a feature can be transferred between regimes. We
find a feature that separates stick-shaped components from compact ones in
one regime, and then use it to change the shape of the pattern in another
regime. To do this we train a second emulator on data from two regimes, so that
the same network has to represent both shapes, and a second SAE on its tokens.
The second SAE has its own dictionary, so a feature number in this section does
not refer to the SAE of Section~\ref{sec:sae}.

\subsection{Two regimes and a regime-conditioned emulator}
\label{sec:stick-regimes}
\begin{figure}[!t]
  \centering
  \includegraphics[width=\textwidth]{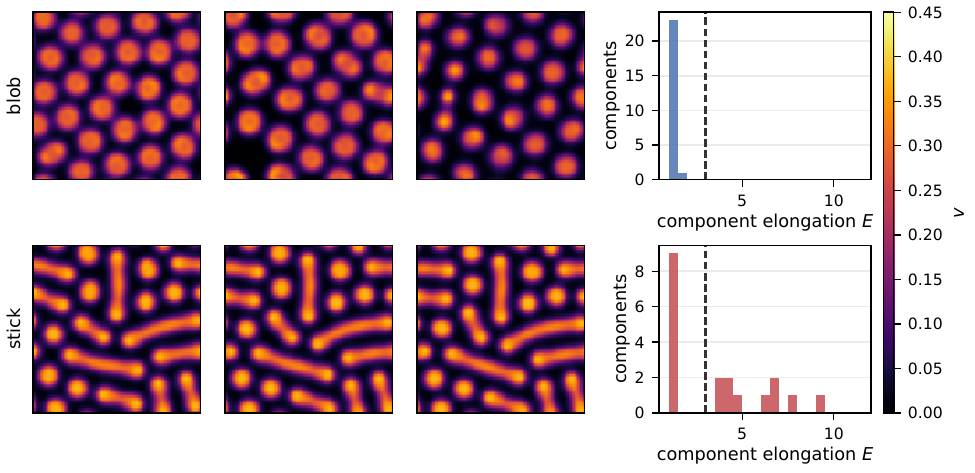}
  \caption{The two regimes of Section~\ref{sec:stick}. Top row: $F = 0.026$,
    $k = 0.059$ (blob regime). Bottom row: $F = 0.036$, $k = 0.062$ (stick
    regime). The first three panels show the field $v$ 4000, 8000 and
    12\,000 steps after a transient of 2000 steps; the right panel shows the
    histogram of component elongation $E$ at the last snapshot. The dashed line
    marks the stick threshold $E = 3$.}
  \label{fig:stick-regimes}
\end{figure}

We use two parameter sets of Eq.~\eqref{eq:gray-scott} on the same
$64 \times 64$ periodic grid as Section~\ref{sec:system}, one that forms
compact spots and one that forms sticks. At $F = 0.026$ and $k = 0.059$ the
system forms separate compact spots, and we call this the \emph{blob regime}.
Like the regime of Section~\ref{sec:system}, it is a regime of compact spots,
but it has a slightly higher feed rate ($F = 0.026$ instead of $0.022$, with
the same $k$). We do not use the regime of Section~\ref{sec:system} here
because an elongated patch of $v$ added to it does not stay elongated, so
there would be no elongated shape for a feature to produce. At $F = 0.026$ the
same patch stays elongated for 500 to 1000 steps before the pattern returns to
compact spots (Appendix~\ref{app:stick-data}). At
$F = 0.036$ and $k = 0.062$ the system forms a mixture of compact spots and
long, roughly straight \emph{sticks}, and we call this the \emph{stick
regime}. Figure~\ref{fig:stick-regimes} shows the two regimes 4000, 8000 and
12\,000 steps after a transient of 2000 steps, as in Fig.~\ref{fig:system}.
Both runs start, like the data of Section~\ref{sec:model}, from 25 small discs
on a slightly irregular lattice (Appendix~\ref{app:emulator-data}), with a
different random placement in each regime. The figure also shows the
distribution of component elongation $E$, defined in
Section~\ref{sec:stick-direction}. In the blob regime only about 6\% of the
covered cells belong to a component with elongation at least 3, while in the
stick regime that fraction is 74\%.

We generate one 160\,000-step trajectory at the blob parameters and one
40\,000-step trajectory at the stick parameters, record a snapshot every
100 steps, split each trajectory into contiguous blocks, and give each example
an integer regime label; the prediction task is as in
Section~\ref{sec:model-task}. The number of examples in each split and the
standardisation are given in Appendix~\ref{app:stick-data}.

We train an emulator with the architecture of
Section~\ref{sec:model-architecture}: an embedding maps the four input values
of each cell to a 32-number token, seven residual blocks with dilations
$1,2,4,8,4,2,1$ update the tokens, and an output layer predicts the change of
$u$ and $v$ over 100 steps. The only addition is a \emph{regime vector}. The
emulator has two learned vectors of 32 numbers, one per regime, which are
trained together with all other weights, and the vector of the given regime is
added to every token right after the embedding. The same weights therefore
implement two transition rules. Which rule is used is decided by the regime
label that we give as input, and is not inferred by the emulator from the
pattern. This is what allows us, in Section~\ref{sec:stick-push}, to keep the
emulator in the blob regime while we push it towards sticks. On the test split,
the one-call RMSE in standardised units is 0.0329 overall, about fifteen times
lower than the 0.4942 obtained by repeating the input, as for the emulator of
Section~\ref{sec:model}. In the stick regime, however, the pattern changes so
slowly that repeating the input is already better than the emulator (0.0028
against 0.0094), although both errors are small. The errors in each regime are
given in Table~\ref{tab:stick-rmse} of Appendix~\ref{app:stick-data}. In a
free rollout in the blob regime the error grows to 0.428 after ten calls, while
coverage and the number of components stay close to the simulation (0.174
against 0.172 and 41 against 41). The rollout is described in
Appendix~\ref{app:stick-data}.

On the block-6 tokens of this emulator we train an SAE with the same architecture
as in Section~\ref{sec:sae}: 32-number tokens, 512 features, of which the 16
largest activations are kept. The training and validation tokens come from
both regimes, so the dictionary is shared by both. The reconstruction score
$R$ of Eq.~\eqref{eq:sae-score} is 0.989 on held-out tokens. The training
settings and the feature statistics are given in Appendix~\ref{app:stick-sae}.

\subsection{A feature for elongated shapes}
\label{sec:stick-direction}
We need a label for the shape of a component. We threshold the field $v$ at
$v > 0.25$, take the four-connected components with at least 8 cells, and
measure the elongation of each component from the $2 \times 2$ covariance
matrix of the row and column positions of its cells
(Eq.~\eqref{eq:stick-covariance} in Appendix~\ref{app:stick-sae}), with the
periodic grid unwrapped around one of its cells,
\begin{equation}
  E = \sqrt{\lambda_1 / \lambda_2},
  \label{eq:stick-elongation}
\end{equation}
where $\lambda_1 \ge \lambda_2 > 0$ are the eigenvalues of the covariance
matrix. A disc has $E \approx 1$ and a rectangle of length $L$ and width $W$ has
$E \approx L/W$. We also record the solidity, the area divided by the
convex-hull area, and the length, width and number of branch points of the
component's skeleton. A component is a \emph{stick} if $E \ge 3$ and its
solidity is at least 0.7. It is a \emph{blob} if $E \le 1.6$, its solidity is
at least 0.7 and its area is between 8 and 200 cells. A branched network with
solidity below 0.5 is labelled \emph{labyrinth} and left out, and the remaining
components are \emph{other}. The validation split of the stick regime contains 540
sticks and 486 blobs; the blob regime has 62 sticks. The number of components
of each class in each split is given in Table~\ref{tab:stick-classes} of
Appendix~\ref{app:stick-sae}.

With this definition we can return to the histograms of
Fig.~\ref{fig:stick-regimes}. In the blob regime, all 24 components of the last
snapshot have $E$ below 1.6, so the pattern consists only of compact spots. In
the stick regime the 19 components fall into two groups: about half have
$E \approx 1$ and are compact spots, and the others have $E$ between 4 and 9
and are sticks. The two regimes therefore differ in the shape of their
components, and the stick regime contains both shapes side by side, which is
what allows us to compare sticks with blobs within a single regime.

We first compare sticks with blobs inside the stick regime, so that both
classes come from the same dynamics and the regime label cannot explain a
difference. Sticks are, however, larger on average than blobs, and a feature
that only measured the size of a component, or the amount of $v$ in it, would
then also separate the two classes. To avoid this, we pair each stick with a
blob of similar size and similar mean $v$. We describe each component by
$\log(\text{area})$ and by the mean of $v$ inside it, and pair each stick, in
random order, with the nearest unused blob in these two numbers. Because the
regime has fewer blobs (486) than sticks (540), all blobs are used, 486 sticks
are kept, and the matched sticks remain larger and slightly less solid. The
two matched sets are compared in Table~\ref{tab:stick-descriptors} of
Appendix~\ref{app:stick-sae}. We repeat the comparison inside the blob regime,
where it uses 62 sticks and 62 matched blobs.

We score each of the 512 features by the component-mean AUROC: the
probability that a randomly chosen stick component has a higher mean activation
of the feature than a randomly chosen blob component, where the activation
of a feature in a component is averaged over its cells. Components, rather
than cells, are the unit of the score, because cells inside one component are
correlated and a cell-level score would look more precise than it is. Since we
select the best of 512 features, we compare its score with a permutation
null and resample components for a bootstrap interval; both are described in
Appendix~\ref{app:stick-sae}. As a control on the token itself, we fit a linear
probe from the 32 token values to the binary stick/blob label and to the
continuous elongation $E$, without using the SAE. If the token already contains
the shape, a high SAE score reflects the dictionary rather than information
that is missing from the layer.

\begin{figure}[!h]
  \centering
  \includegraphics[width=\textwidth]{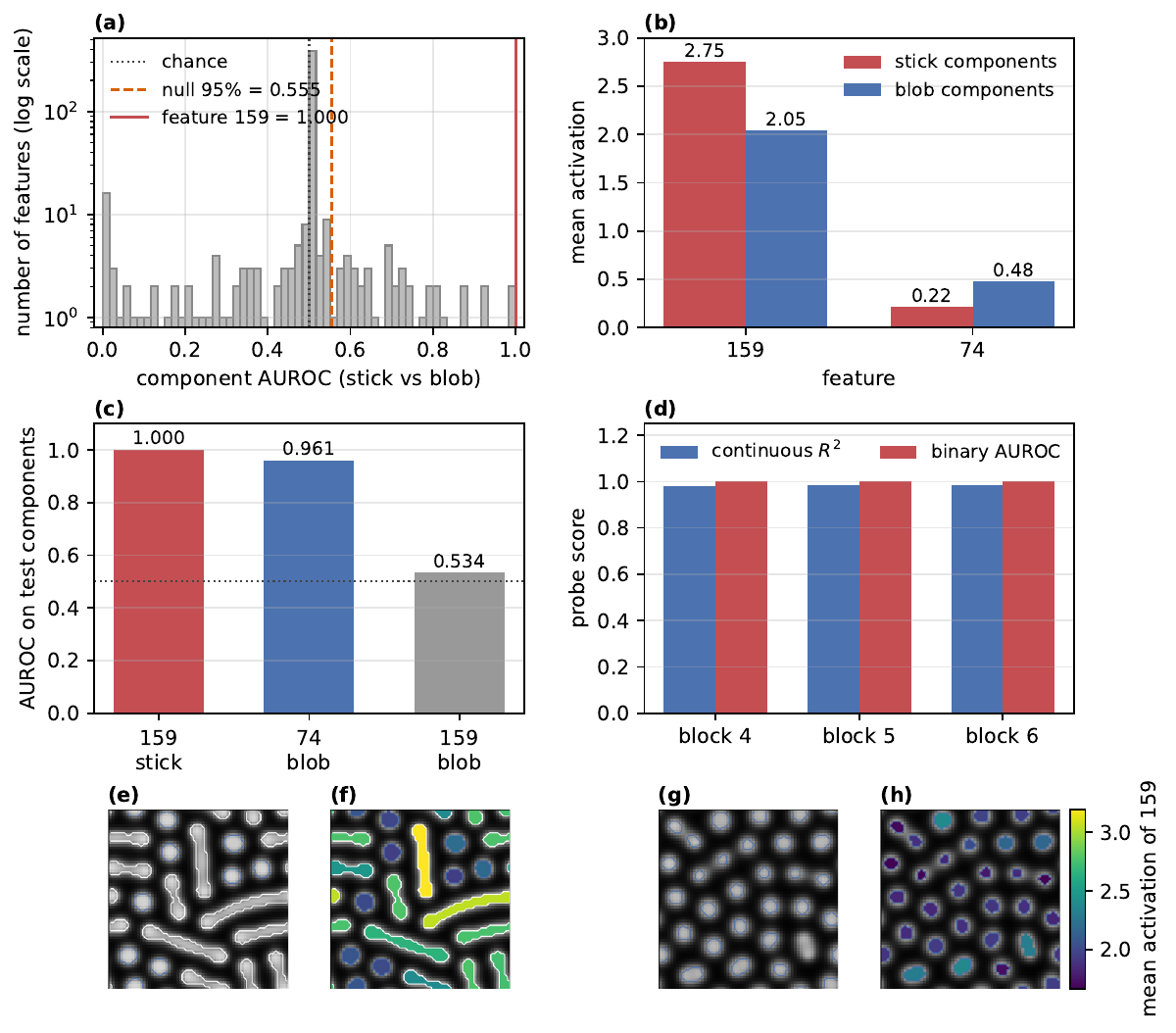}
  \caption{The elongated-shape feature in the stick regime. (a) Histogram of
    the component-mean AUROC of the 512 features for stick against blob, on
    validation components; the dotted line is chance, the dashed line is the
    95th percentile of the permutation null (0.555) and the red line is
    feature 159. (b) Mean activation of features 159 and 74 on stick and
    matched blob components of the stick regime, on validation. (c) Test
    AUROC of 159 in the stick regime, 74 in the blob regime, and 159 applied
    to the blob regime; the first two generalise, the last does not. (d)
    Linear probe from the 32 token values to the binary label and to
    elongation; it does not use the SAE. (e)--(h) Two test states, one from
    the stick regime (e, f) and one from the blob regime (g, h). Panels (e)
    and (g) show $v$ with sticks outlined in white and blobs in blue; panels
    (f) and (h) colour each component by the mean activation of feature 159,
    on a common scale.}
  \label{fig:stick-components}
\end{figure}

Figure~\ref{fig:stick-components} summarises the scores. Feature 159
separates sticks from blobs with AUROC 1.000 on validation and 1.000 on test,
far above the permutation null. Feature 333 comes close, with 0.9998, while
most features score near 0.5. Feature 159
is active on both classes, but more on sticks. Its mean activation is 2.75 on
stick components and 2.05 on matched blob components, and its component score
correlates 0.86 with $E$. The control feature 473 scores 0.500. We also show
the opposite case, the feature most active on blobs relative to sticks. Within
the stick regime feature 74 is the reverse of 159, with AUROC 1.000 for blobs
against sticks. Ten features reach this value, and we show the one with the
lowest index. The token-only probe reaches AUROC 1.000 for the binary label and
$R^2 = 0.98$ for continuous $E$ at blocks 4, 5 and 6. The shape can therefore
already be read linearly from the 32 token values, and the SAE gathers this
information into a single feature. All scores are collected
in Table~\ref{tab:stick-scores} of Appendix~\ref{app:stick-sae}.

Feature 159 does not transfer to the blob regime. Applied without refitting
to the matched sticks and blobs there, it scores 0.534 on test. In the blob
regime, sticks are best separated from blobs by another feature, 74, with test
AUROC 0.961 (Table~\ref{tab:stick-scores}). This is the same feature that is
more active on blobs in the stick regime, so its meaning flips between the two
regimes. The
representation of shape therefore depends on the regime as well as on the
network. A related observation has been made for sparse Koopman autoencoders,
whose active latent coefficients differ between dynamical
regimes~\cite{li2026sparsekoopman}. The matched sets still differ in size and
solidity, so feature 159 may also encode area or solidity, which we cannot
exclude with this comparison.

\subsection{Holding the stick feature on}
\label{sec:stick-push}
A high AUROC shows that the activation of feature 159 is associated with
elongated components in the stick regime. To test whether the emulator
uses it to produce elongated shapes, we hold it on while the emulator runs in
the blob regime.

We build a slightly blurred spatial footprint from the activation of feature
159 on a real stick component, normalised so that its peak is 1, and place
copies at three distinct random sites of a blob-regime state. How the footprint
is built is described in Appendix~\ref{app:stick-push}. Overlapping copies are
combined by taking the larger amplitude,
\begin{equation}
  A(x) = \max_{s=1,2,3} A_s(x).
  \label{eq:stick-footprint}
\end{equation}
At every call we encode the block-6 token $\mathbf{h}(x)$ of every cell with
the SAE, increase the activation $z_{159}$ by $a A(x)$, and decode
the modified activations,
\begin{equation}
  \mathbf{h}(x) \leftarrow \mathrm{decode}\left( \mathrm{encode}(\mathbf{h}(x))
  + a A(x)\,\mathbf{1}_{159} \right),
  \label{eq:stick-push}
\end{equation}
where $\mathbf{1}_{159}$ is the vector with 1 in entry 159 and 0 elsewhere. We set $a = 4\bar{h}$,
where $\bar{h}$ is the mean norm of the tokens of the initial state, so that the
push is scaled to the token size. The control runs the same encode/decode
path with $a = 0$, so the two runs differ only in the added stick activation.
We use 120 blob-regime test states and follow each for 20 calls, once with the
push and once with its control. At each call we measure, within 8 cells of the
three sites, the share of cells that belong to an elongated component
($E \ge 3$) and the number of such components. We also record the share over
the whole grid and the coverage.

\begin{figure}[!t]
  \centering
  \includegraphics[width=\textwidth]{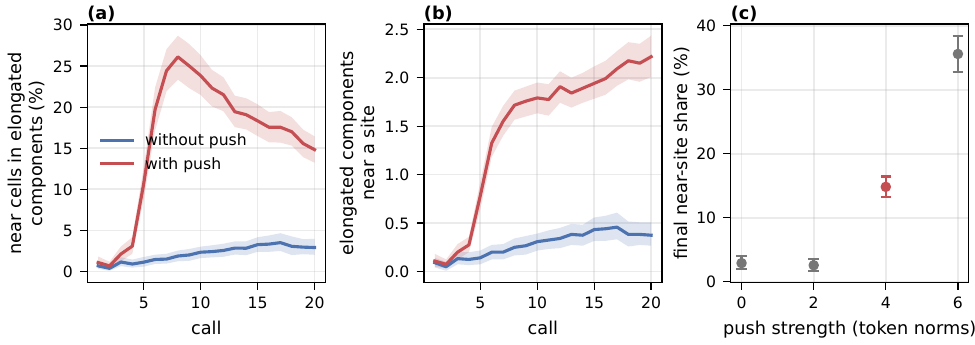}
  \caption{Outcomes of the push over 20 calls, averaged over 120 blob-regime
    test states with 95\% bands. Left: share of cells within 8 cells of a site
    that belong to an elongated component. Middle: number of elongated
    components near a site. Right: final near-site share against the push
    strength, from $a = 0$ to $6\bar{h}$. The control is the same SAE encode/decode
    path with $a = 0$.}
  \label{fig:stick-push}
\end{figure}

Figure~\ref{fig:stick-push} shows the outcomes. The push creates elongated
components near the sites. At call 20 the share of near cells in elongated
components is 14.8\% with the push and 2.9\% without it, a difference of 11.9
percentage points (95\% bootstrap interval over states [10.0, 13.7]); the
number of elongated components near a site rises from 0.38 to 2.22 (+1.84
[1.62, 2.05]). In 88.3\% of the 120 states [82.5, 93.3] the pushed run ends
with more elongated components near a site than its control. The curves
separate at call 5: the near-site share is 3.1\% at call 4, 10.7\% at call 5,
peaks at 26.1\% at call 8, and declines to 14.8\% by call 20, while the control
drifts from 0.7\% to 2.9\%. The number of elongated components keeps rising, so
the drop in share after the peak reflects smaller components rather than a loss
of sticks. Over the whole grid the share rises from 1.5\% to 3.0\% and coverage
from 18.1\% to 18.8\%, so the change is local and the field stays in the blob
regime. In a strength sweep the final share is 2.6\% at $a = 2\bar{h}$, the same as
the control, 14.8\% at $a = 4\bar{h}$ and 35.6\% at $a = 6\bar{h}$. A weak push does
nothing; the effect needs between two and four times the token norm.

A perturbation of similar size that does not involve the stick feature could
also create sticks. To test this, we repeat the run at the same sites with the same
footprint, but change the field $v$ directly instead of the SAE activation. Each
field control adds to $v$ a change whose root-mean-square near the sites equals
the change that the push produces on its first call; the controls also pass
through the same SAE encode/decode path with no added activation. A random
smooth pattern in the footprint makes almost no sticks by call 8 (1.2\%
against 26.1\% for the push) and fragments the field later. Adding $v$ in the
stick-shaped footprint creates sticks more slowly than the push (10.8\% at call
8, with smaller components early) and by call 20 its share catches up. A
stick-shaped patch of $v$ therefore also creates sticks; the push is not the
only route. Its advantage is speed and the size of the components it creates
early in the run. The outcomes of all controls are given in
Table~\ref{tab:stick-controls} and Fig.~\ref{fig:stick-controls} of
Appendix~\ref{app:stick-push}.

These results show that a feature found by observation in one regime can act
as a control knob in another state of the same emulator, producing the
elongated shape its label describes. Feature 159 does not rank shapes in the
blob regime, yet holding it on still produces elongated components there. The
causal test is inside the emulator only, and the limitations of the study are
listed in Appendix~\ref{app:stick-limitations}.

\section{Conclusion}
\label{sec:conclusion}
We trained a convolutional emulator of the Gray--Scott model and a TopK sparse
autoencoder on the activations of its last convolutional block, and asked
whether the resulting features can be interpreted and tested against the
physics the emulator reproduces. The SAE was never given physical quantities,
equations or future states. Its features nevertheless recover the local fields
and the reaction term almost perfectly, while spatial derivatives and
event-related patterns are spread over several features
(Section~\ref{sec:features-physical}). Features also accompany spot division
systematically, even though division was not part of the SAE training. This is
a stronger statement than prediction accuracy alone: the internal
representations can be read in terms of quantities that are meaningful for the
simulated system.

Interpretation becomes testable once observation, attribution and intervention
are kept separate. Because the output layer is linear in the last-layer token,
the prediction can be decomposed exactly into one contribution per active
feature (Section~\ref{sec:attribution}). Attribution selects candidates and
shows how features combine at a specific place and time, but it does not by
itself establish that the emulator relies on a feature. Steering closes that
gap: reversing or amplifying feature 402 displaces spots in the direction
predicted by its write; removing feature 213, the clearest observational
marker of division, leaves splitting nearly unchanged; and removing a group of
seven features selected by attribution suppresses a large part of the
splitting (Section~\ref{sec:steering}). These results also show the limits of
each method. A feature can mark an event without driving it, and a feature
with a small local attribution can still control the dynamics when changed.

The regime study makes the dependence on context explicit
(Section~\ref{sec:stick}). In the stick regime the shape of a component can
already be read linearly from the token, and the SAE gathers it into a single
feature that separates elongated sticks from compact blobs. This feature does
not transfer to the blob regime, where another feature separates the two
classes, so the same shape is represented differently in the two regimes.
Holding that feature on in blob states creates elongated
components. Adding $v$ directly in the same stick-shaped footprint also creates
sticks, only more slowly, so the feature is not the only route to this shape.
The test shows how the emulator uses the feature, not how the Gray--Scott
system itself behaves. Finally, the matched sticks remain larger and slightly
less solid than the blobs, so the feature may also respond to size or
solidity.

These results support a view of interpretability as an empirical, multi-step
test rather than a one-shot explanation. Sparse autoencoders provide a
dictionary of candidate features; observation links them to physical
quantities; attribution explains individual predictions; steering tests
whether the emulator uses them; and transfer across regimes checks whether an
interpretation is local or general. For scientific emulators, the payoff is
not only a clearer account of how the network predicts, but also a way to
detect when a learned representation depends on features of a particular
training regime. Applying this pipeline to other physical systems and
architectures, and testing features jointly rather than one at a time, is a
natural next step.

\section*{Acknowledgements}
The authors acknowledge support from the Netherlands eScience Center through its R\&D agenda, and thank Dr Elena Ranguelova and Dr Gijs van den Oord for guidance and valuable suggestions.
The authors also acknowledge the use of AI tools for this work, including software development and preparation of the manuscript. All outputs were reviewed, edited, and verified by the authors, who take full responsibility for the final content.

% Appendices: technical details that support the main text.
\appendix
\section{Emulator: data, architecture, training and evaluation}
\label{app:emulator}
%\draftsource{\href{file:///home/simone/Dropbox/eScience_projects/Mechanistic-Interpretability/internal_projects/project_4/README.md\#2-the-task-and-the-data}{README \S2: The task and the data} and \href{file:///home/simone/Dropbox/eScience_projects/Mechanistic-Interpretability/internal_projects/project_4/README.md\#3-the-emulator}{README \S3: The emulator}}
In this appendix we give the full details of the emulator described in
Section~\ref{sec:model}.

\subsection{Data}
\label{app:emulator-data}
All data used to train and evaluate the emulator come from one simulation of
Eq.~\eqref{eq:gray-scott} with the settings of Section~\ref{sec:system}
($64 \times 64$ periodic grid, $F = 0.022$, $k = 0.059$, $D_u = 0.16$,
$D_v = 0.08$, $\Delta t = 1$). The grid starts from the uniform state
$u = 1$, $v = 0$ with 25 discs of radius 3 cells in which $u = 0.5$ and
$v = 0.25$. The discs are placed on a $5 \times 5$ lattice, and each disc is
shifted by a random amount (random seed 0) so that the initial pattern is not
perfectly regular. The first 2000 steps are discarded, so that the system has
left this artificial initial condition. The state is then recorded every 100
steps for 160\,000 steps, giving a sequence of 1601 snapshots.

Each example consists of two consecutive snapshots as input and the next
snapshot as target, so that consecutive examples overlap by one snapshot. The
sequence is divided in time into three contiguous blocks, used for training
(70\%), validation (15\%) and testing (15\%). Between the blocks, 20 snapshots
(2000 steps) are left out. This gap ensures that no validation or test example
shares a snapshot with, or immediately follows, a training example. The result
is 1092 training, 234 validation and 233 test examples. The three blocks are
different periods of the same simulation, not independent simulations. In the
test data, the fraction of the grid covered by spots ($v > 0.25$) ranges from
$0.013$ to $0.204$, so the test set contains both sparse and dense patterns.

The two fields have different typical values and ranges. To give them a
comparable weight in the loss, each field is standardised by subtracting its
mean and dividing by its standard deviation. Both are computed once, over all
cells and all training inputs, giving $0.700 \pm 0.189$ for $u$ and
$0.081 \pm 0.100$ for $v$. The same values are used for all three data blocks
and for the free rollouts.

To choose the feed and decay rates, we integrated 24 combinations of $(F, k)$
for 8000 steps, all from the same initial condition of 25 small discs with
$u = 0.5$ and $v = 0.25$. Most combinations end in a spatially uniform state,
and the remaining ones form stripes, labyrinths or nearly regular lattices of
spots.

Choosing these parameters does not make the spot pattern the only possible
outcome. The uniform state $u = 1$, $v = 0$ remains a stable fixed point of
Eq.~\eqref{eq:gray-scott} for all values of $F$ and $k$~\cite{pearson1993complex},
so at $F = 0.022$, $k = 0.059$ the system is bistable: depending on the initial
condition, it either sustains a population of spots or dies out to the uniform
state. A small amount of $v$ added to the uniform state decays away, while a
sufficiently large perturbation grows into a spot that sustains itself; the
dark background between the spots in Fig.~\ref{fig:system} is, locally, this
uniform state. Starting from five random arrangements of the same 25 discs,
four runs died out and only one kept its spots. The data used in this paper
come from a run in which the spots persist.

\subsection{Architecture}
\label{app:emulator-architecture}
\begin{figure}[ht]
  \centering
  \includegraphics[width=\textwidth]{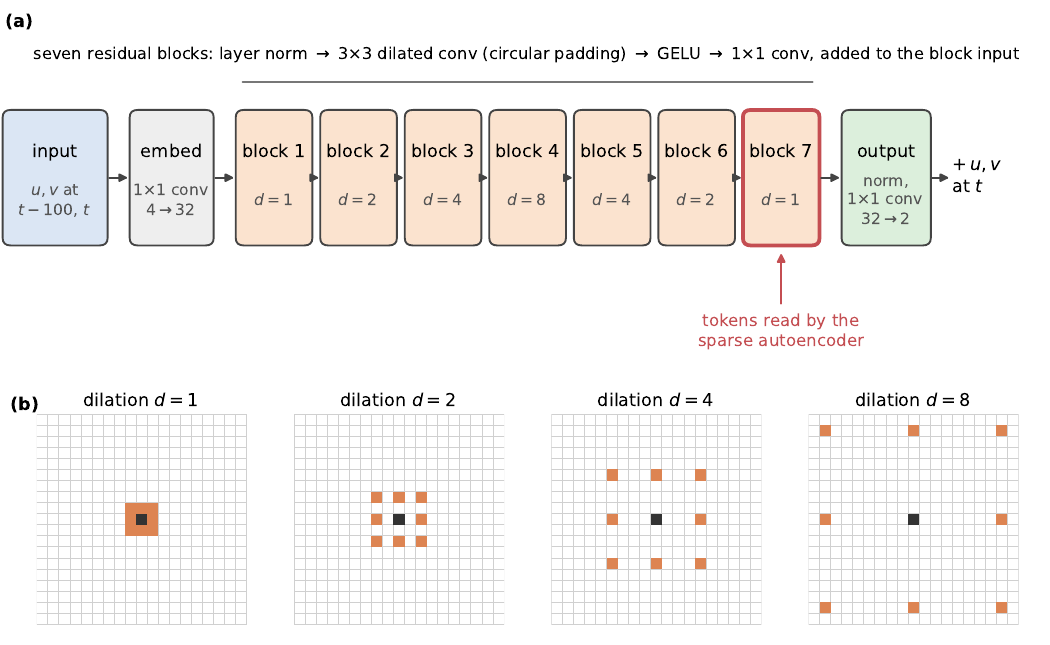}
  \caption{(a) Architecture of the emulator. The input consists of $u$ and $v$
    at times $t-100$ and $t$ at every cell. An embedding layer maps them to
    tokens of 32 numbers, seven residual blocks with dilation $d$ update the
    tokens, and an output layer predicts the change in $u$ and $v$, which is
    added to the state at time $t$. The SAE reads the tokens
    produced by the last block. (b) Cells combined by a $3 \times 3$ kernel
    (orange) around a central cell (black) for dilations $d = 1, 2, 4$ and $8$.}
  \label{fig:architecture}
\end{figure}

Figure~\ref{fig:architecture}a shows the architecture, and
Table~\ref{tab:emulator} lists its settings. The input of the network has four
channels per cell, $u$ and $v$ at times $t - 100$ and $t$. The embedding is a
$1 \times 1$ convolution, that is, the same linear map applied to every cell,
which turns these four numbers into a token of 32 numbers.

Each of the seven residual blocks then performs the following operations on
the tokens $\mathbf{h}$, in this order.
\begin{enumerate}
  \item A layer normalisation~\cite{ba2016layer} rescales the 32 numbers of each
        token to zero mean and unit variance, followed by a learned scale and
        shift. This keeps the values in a similar range in every block.
  \item The grid is padded by $d$ cells on each side with values taken from the
        opposite side of the grid (circular padding), where $d$ is the dilation
        of the block.
  \item A $3 \times 3$ convolution with dilation $d$ combines each token with
        the tokens of the eight cells at distance $d$ along the rows, columns
        and diagonals (Fig.~\ref{fig:architecture}b). It maps 32 channels to
        32 channels.
  \item A Gaussian error linear unit (GELU)~\cite{hendrycks2016gelu}, a smooth
        nonlinear function that is
        close to zero for negative inputs and close to the identity for
        positive ones, is applied to every number.
  \item A $1 \times 1$ convolution maps the 32 channels to 32 channels at each
        cell.
  \item The result is added to the input of the block, $\mathbf{h} \leftarrow
        \mathbf{h} + \text{(steps 1--5)}$, which makes the block
        residual~\cite{he2016deep}.
\end{enumerate}
The dilations of the seven blocks are 1, 2, 4, 8, 4, 2 and 1. Since a block
with dilation $d$ extends the region that influences a token by $d$ cells in
each direction, the output at a cell depends on all cells up to
$1 + 2 + 4 + 8 + 4 + 2 + 1 = 22$ positions away, a receptive field of
$45 \times 45$ cells.

We checked this value on the trained network. In 120 validation states, both
fields were changed at one cell, in both input frames, by $+0.5$ and by $-0.5$
standard deviations, and the difference between the two resulting tokens of
the seventh block was averaged over the states. Along the row through the
perturbed cell, the response is largest at the cell itself, decays within
about 12 cells, and is exactly zero beyond 22 cells, as expected from the
architecture.

The output layer applies a layer normalisation followed by a $1 \times 1$
convolution from 32 channels to 2. Its result is the predicted change of the
standardised $u$ and $v$ over 100 steps, which is added to the input at time
$t$ to obtain the prediction at time $t + 100$.

The network has 72\,866 trainable parameters. The embedding has 160 ($4 \times
32$ weights and 32 biases). Each block has 10\,368, of which 64 belong to the
layer normalisation, 9248 to the $3 \times 3$ convolution
($3 \times 3 \times 32 \times 32$ weights and 32 biases) and 1056 to the
$1 \times 1$ convolution. The output layer has 130, of which 64 belong to the
layer normalisation and 66 to the final convolution. The SAE
reads the tokens at the output of the seventh block, before the output layer.

\begin{table}[ht]
  \centering
  \caption{Emulator architecture and training settings.}
  \label{tab:emulator}
  \begin{tabular}{ll}
    \hline
    Input & $u, v$ at $t-100$ and $t$, on a $64 \times 64$ grid \\
    Embedding & $1 \times 1$ convolution, $4 \rightarrow 32$ channels \\
    Residual blocks & 7, width 32, kernel $3 \times 3$, circular padding \\
    Dilations & 1, 2, 4, 8, 4, 2, 1 \\
    Receptive field & 22 cells in each direction ($45 \times 45$) \\
    Output & layer norm, $1 \times 1$ convolution $32 \rightarrow 2$, \\
           & added to the input at $t$ \\
    Parameters & 72\,866 \\
    \hline
    Loss & mean squared error on standardised fields \\
    Optimiser & Adam, initial learning rate $10^{-3}$, no weight decay \\
    Learning-rate schedule & cosine annealing over 80 epochs \\
    Batch size & 16 examples \\
    Epochs & 80 (epoch with lowest validation error kept: 74) \\
    \hline
  \end{tabular}
\end{table}

\subsection{Training}
\label{app:emulator-training}
The emulator is trained to make a single prediction, 100 steps ahead. The loss
is the mean squared error between the predicted and the true standardised
fields, averaged over both fields and all cells. Each training example is a
whole $64 \times 64$ grid, so the circular padding acts during training exactly
as it does during a free rollout.

We use the Adam optimiser~\cite{kingma2015adam} with an initial learning rate
of $10^{-3}$ and batches of 16 examples, drawn in a new random order in every
epoch. The learning rate decreases from $10^{-3}$ towards zero over the 80
epochs following a cosine curve (cosine annealing~\cite{loshchilov2017sgdr},
without restarts). After every epoch, the mean squared error on the validation
data is computed, and at the end of training the parameters of the epoch with
the lowest validation error are kept. This is epoch 74, with a validation error
of $0.0011$ (an RMSE of $0.033$). Training takes about 40 minutes on four CPU
threads, with random seed 0.

\subsection{Evaluation}
\label{app:emulator-evaluation}
For a set of $N$ examples, we compute the RMSE in
standardised units,
\begin{equation}
  \mathrm{RMSE} = \sqrt{\frac{1}{2 N L^2} \sum_{n=1}^{N} \sum_{c \in \{u, v\}}
  \sum_{i=1}^{L^2} \left( \hat{y}_{n,c,i} - y_{n,c,i} \right)^2 } ,
  \label{eq:rmse}
\end{equation}
where $L = 64$ is the size of the grid, $y$ is the true standardised field and
$\hat{y}$ the prediction. We compare the emulator with two forecasts that
require no learning. The first repeats the most recent input, $\hat{y} = $ the
state at time $t$. The second predicts, at every cell, the average value of each
field over all examples of the evaluated data block. Since the fields are
standardised, this second forecast gives an RMSE close to 1.
Table~\ref{tab:emulator-rmse} reports the three errors on all data blocks. The
emulator error is similar on the three blocks, slightly increasing from the
training to the test data.

\begin{table}[ht]
  \centering
  \caption{Single-call RMSE in standardised units, Eq.~\eqref{eq:rmse}, for the
    emulator and for the two reference forecasts.}
  \label{tab:emulator-rmse}
  \begin{tabular}{lccc}
    \hline
    & Training & Validation & Test \\
    \hline
    Emulator & 0.028 & 0.033 & 0.040 \\
    Repeat the most recent input & 0.535 & 0.553 & 0.516 \\
    Average field & 1.000 & 0.999 & 0.997 \\
    \hline
  \end{tabular}
\end{table}

For the free rollouts, 16 starting examples are taken at regular intervals from
the validation data. From each of them, the emulator is applied ten times in a
row, each time using its own last two predictions, or the last input and the
first prediction, as input. The true continuation is obtained by running the
simulation for 1000 steps from the most recent snapshot of the same starting
example, recording the state every 100 steps. After each call, we compute the
RMSE between the emulator and the simulation, the fraction of the grid
covered by spots, and the number of spots. A cell is counted as part of a spot
when $v > 0.25$. Spots are counted by taking the cells with $v > 0.25$ in order
of decreasing $v$. Each cell that is not yet assigned becomes the centre of a
new spot, and all cells within a radius of 4 cells from it are assigned to that
spot. Coverage and spot numbers are averaged over the 16 rollouts. The RMSE is
$0.037$, $0.118$, $0.248$ and $0.684$ after 1, 2, 4 and 10 calls, while after
10 calls the coverage is $0.119$ for the emulator and $0.120$ for the
simulation, and the number of spots is $31.5$ and $31.0$, respectively. Because
the validation data were also used to select the training epoch, the free
rollouts are not a fully independent test.

\section{Sparse autoencoder: data, architecture and training}
\label{app:sae}
%\draftsource{\href{file:///home/simone/Dropbox/eScience_projects/Mechanistic-Interpretability/internal_projects/project_4/README.md\#4-the-sparse-autoencoder}{README \S4: The sparse autoencoder}}
In this appendix we give the complete settings of the SAE of
Section~\ref{sec:sae}. All values correspond to the run reported in the
accompanying code~\cite{saegrayscott}, with the options listed in
Table~\ref{tab:sae}.

\subsection{Tokens}
\label{app:sae-tokens}
The SAE is trained on the output of the seventh residual block of the emulator,
the layer called \texttt{blocks.6} in the code, which is the input of the
output layer (Fig.~\ref{fig:architecture}). The activations are recorded with
the trained emulator in evaluation mode and used as they are, without any
normalisation. Each input example produces one token of 32 numbers for each of
the $64 \times 64$ cells. The training tokens come from the first 300 examples
of the training data, which form the earliest part of the training period, and
the validation tokens from the first 60 examples of the validation data. This
gives $300 \times 4096 = 1\,228\,800$ training tokens and
$60 \times 4096 = 245\,760$ validation tokens. The tokens are shuffled and
treated as independent samples, so the SAE never receives the position of a
cell or the identity of the example it comes from.

\subsection{Architecture}
\label{app:sae-architecture}
The encoder is a linear layer from 32 to 512 numbers with a bias, followed by a
ReLU, as in Eq.~\eqref{eq:sae-encoder}. Of the 512 resulting scores, the 16
largest are kept and all others are set to zero. Since the ReLU can set scores
to zero, a token could in principle have fewer than 16 active features, but in
the trained SAE every training token has exactly 16. The decoder is a linear
layer from 512 to 32 numbers without a bias, whose columns are the directions
$\mathbf{d}_i$ of Eq.~\eqref{eq:sae-decoder}. After every optimisation step,
each direction is rescaled to unit length. This fixes the scale of the
directions, so that the size of a feature's contribution is carried entirely by
its activation $z_i$ and activations of different features can be compared. The
decoder weights are initialised to zero and the encoder weights with the
default initialisation of PyTorch. The SAE has 33\,280 parameters, 16\,896 in
the encoder ($32 \times 512$ weights and 512 biases) and 16\,384 in the
decoder.

\begin{table}[ht]
  \centering
  \caption{SAE settings.}
  \label{tab:sae}
  \begin{tabular}{ll}
    \hline
    Layer & output of the seventh block (\texttt{blocks.6}) \\
    Token size & 32 \\
    Number of features & 512 \\
    Active features per token ($k$) & 16 \\
    Parameters & 33\,280 \\
    \hline
    Training tokens & 1\,228\,800 (first 300 training examples) \\
    Validation tokens & 245\,760 (first 60 validation examples) \\
    Loss & mean squared reconstruction error \\
    Optimiser & Adam, initial learning rate $10^{-3}$ \\
    Learning-rate schedule & cosine annealing over 120 epochs \\
    Batch size & 4096 tokens \\
    Epochs & 120 (model after the last epoch is kept) \\
    Inactive features & resampled after every epoch except the last \\
    \hline
  \end{tabular}
\end{table}

\subsection{Training}
\label{app:sae-training}
The loss is the mean squared difference between $\hat{\mathbf{h}}$ and
$\mathbf{h}$, averaged over the 32 components and the tokens of a batch. We use
the Adam optimiser~\cite{kingma2015adam} with an initial learning rate of
$10^{-3}$, decreased towards zero over the 120 epochs with cosine
annealing~\cite{loshchilov2017sgdr}, and batches of 4096 tokens drawn in a new
random order in every epoch. 

A feature that is never among the 16 largest scores receives no gradient and
would remain unused for the rest of the training. To avoid this, at the end of
every epoch except the last, each feature that was not active in any batch
during that epoch is reinitialised. For each such feature, a random training
token $\mathbf{h}$ is drawn and its reconstruction error
$\mathbf{h} - \hat{\mathbf{h}}$, rescaled to unit length, becomes the new
direction $\mathbf{d}_i$. The encoder weights of the feature are set to the same
direction, multiplied by the median length of the rows of $W_e$, its bias is set
to zero, and the corresponding moment estimates of the optimiser are reset. A
resampled feature thus starts by describing a part of the tokens that the other
features fail to reconstruct.

\subsection{Evaluation}
\label{app:sae-evaluation}
The reconstruction score of Eq.~\eqref{eq:sae-score} is computed as
\begin{equation}
  R = 1 - \frac{\frac{1}{32M} \sum_{m=1}^{M} \lVert \mathbf{h}_m -
      \hat{\mathbf{h}}_m \rVert^2}
      {\frac{1}{32} \sum_{j=1}^{32} \mathrm{Var}_m\!\left( h_{m,j} \right)} ,
\end{equation}
where $M$ is the number of tokens, $h_{m,j}$ is component $j$ of token $m$, and
$\mathrm{Var}_m$ is the variance over the tokens. The denominator is the error
that would be obtained by replacing every token with the average token, so
$R = 0$ corresponds to this trivial reconstruction.

For the PCA, the training tokens are centred, their
$32 \times 32$ covariance matrix is computed, and its eigenvalues are sorted in
decreasing order. The numbers reported below are the
smallest numbers of eigenvalues whose sum reaches 95\% and 99\% of the total.
The firing rate of a feature is the fraction of training tokens in which its
activation $z_i$ is larger than zero.

On the training tokens, 8 principal components account for 95\% of the token
variance and 19 for 99\%. The 512 SAE directions therefore cannot all be
perpendicular, and many partly overlap; two features with similar directions
can still be distinct because they are active in different tokens.

In the trained SAE every token has exactly 16 active features. Twelve features
are active in more than half of the tokens, while 366 are active in fewer than
1\% and 273 in fewer than 0.1\%. Every feature is active at least once, but the
rarest one is active in a single token out of more than a million.

\section{Feature studies: probes, division and attribution}
\label{app:feature-details}
In this appendix we collect technical details of the studies in
Sections~\ref{sec:features-physical}--\ref{sec:steering}: the probe fitting and
additional feature examples, the division-event analysis, the derivation of the
exact attribution, and the selection of the splitting group.

\subsection{Probes and additional feature examples}
\label{app:probes}
The probes of Section~\ref{sec:physical-probes} are fitted on all cells of 60
validation states of the long simulation and tested on three new simulations
with the same parameters and different random seeds, which place the initial
discs differently. Each new simulation is run to the same time as the fitting
states and recorded for 150 states. A small regularisation is added to keep
the fit numerically stable; it has no practical effect. The $R^2$ of
Eq.~\eqref{eq:r2} is summed over all cells of the three test simulations.

For every quantity, the probe on the 512 features does at least as well as the
probe on the 32 token values, and in some cases much better. For the Laplacian
of $v$, for example, $R^2$ rises from 0.755 to 0.915. The SAE therefore loses
none of the information about these quantities that a linear probe can find
in the token, and for some of them it makes this information easier to read.
This is possible because the features are a nonlinear function of the token,
through the ReLU and the selection of the 16 largest scores, so a linear probe
on the features can follow quantities that are not linear in the token. Since
the probes are tested on simulations that were not used to fit them, the gain
is not a result of overfitting the fitting data.

Figure~\ref{fig:profiles} uses validation states that were used neither to
train the SAE nor to fit the probes. The first two columns show the quantity
and the feature in the same snapshot, so one can see where on the grid the
feature is active. The last two columns summarise all cells of 54 states. The
cells are sorted into ten equal groups by the quantity, and for each group we
show how often the feature is active (third column) and how strong it is when
active (fourth column). The band covers the middle 50\%, open markers are
groups with fewer than 30 active cells, and $r$ is the Pearson correlation
over all cells, including those where the feature is not active. Separating
the two matters for an SAE, since a feature can respond to a quantity by
switching on and off, by changing its strength, or both.

The other features selected by the probes behave in a similar way to the three
shown there. They respond to the quantity, but over only part of its range, or
together with other properties. Feature 371 is active more often, and more
strongly, where the vertical gradient of $v$ is positive, feature 463 where the
gradient is small, and feature 45 far from the nearest spot centre. Feature 94,
associated with the past change of $v$, is rare and active in at most 16\% of
the cells even where $v$ decreased the most.

\subsection{Division events}
\label{app:division}
We detected divisions in six new simulations with the same parameters and
different random seeds. A division is a spot that splits into two spots that
persist afterwards, and $t$ is the last recorded time before the split. At
that time the spot has two maxima of $v$ joined by a narrower neck. The
\emph{waist} is the cell with the lowest $v$ on the line between the two
maxima, together with its eight neighbours. Each dividing spot is paired with
a control spot: a spot of similar size in the same snapshot that does not split
in the following 300 steps. Three of the six simulations are used to select
the features, and the results are reported on the other three.

For the whole-spot comparison, every feature is averaged over all cells of the
dividing spot and over all cells of the control, from $t-200$ to $t+300$,
following each spot in time. To select features, we take for every feature the
difference between these two averages at time $t$, average it over the pairs of
the selection simulations, and divide it by the typical size of that feature's
values, so that weak and strong features can be compared. A large positive
score means the feature is clearly higher in dividing spots than in controls,
and a large negative score the opposite. Figure~\ref{fig:division-timecourse}
shows four of the features with the highest or lowest scores. Feature 213
rises as the spot stretches, is highest at $t$, and drops once the spot has
split; at $t$ it is higher in the dividing spot than in its control in 80\% of
the pairs. Feature 412 is raised from $t$ to $t+100$, feature 369 peaks just
after the split at $t+100$, and feature 310 decreases in the dividing spot.
All four are also active in the controls, and an average over the whole spot
does not show where the activity is.

To locate the activity we compare the waist at time $t$ with the centre of the
control, defined as the cell with the highest $v$ and its eight neighbours.
For each feature we measure the fraction of cells in which it is active in
these two regions. On the selection simulations we keep the five features with
the largest excess at the waist and the three with the largest excess at the
control centre, reported in Table~\ref{tab:division}. The same eight features
show the same difference when the waist is compared with the rest of the
dividing spot. Feature 369 is almost never active at the waist, although it is
raised over the whole dividing spot, so whole-spot averages and local
comparisons give complementary information.

\begin{table}[ht]
  \centering
  \caption{Percentage of active cells at the waist of a dividing spot and at
    the centre of its control, in three simulations not used to select the
    features. Each entry gives the range over the three simulations. Feature
    369 was selected in the whole-spot comparison of
    Fig.~\ref{fig:division-timecourse}.}
  \label{tab:division}
  \begin{tabular}{rcc}
    \hline
    Feature & Waist (\%) & Control centre (\%) \\
    \hline
    474 & 98.0--99.6 & 43.9--54.2 \\
    403 & 80.7--86.5 & 30.2--35.3 \\
    213 & 76.1--85.6 & 16.9--32.1 \\
    384 & 69.7--76.1 & 16.4--18.2 \\
    336 & 50.6--74.3 & 11.1--14.7 \\
    283 & 42.2--50.1 & 78.6--84.0 \\
    81  & 33.7--50.1 & 84.5--91.9 \\
    394 & 3.6--6.2   & 35.6--41.9 \\
    369 & 0.0--0.4   & 10.7--13.6 \\
    \hline
  \end{tabular}
\end{table}

\subsection{Exact attribution}
\label{app:attribution-derivation}
An attribution assigns to every feature $f$ a number $c_f$, its
\emph{contribution} to an output $y$. The most important property of an
attribution is completeness~\cite{sundararajan2017axiomatic}, which requires
the contributions, together with a part $c_0$ that does not depend on any
feature, to add up exactly to the output, $y = c_0 + \sum_f c_f$. When the
output depends nonlinearly on the features, different attribution methods give
different answers, and each is only an approximation. When the output is a
linear function of the features, $y = b + \sum_f z_f w_f$, with activations
$z_f$ and fixed weights $w_f$, the answer is unique and exact, $c_f = z_f w_f$
and $c_0 = b$. Contributions through the final linear layer of a network are
commonly used in this way to interpret language models~\cite{elhage2021mathematical}.

Our emulator is close to this ideal case. After the last convolutional block,
whose tokens the SAE reads, the network applies only two operations, and both
act on each cell separately. The first is a layer normalisation. It computes
the mean $\mu$ and the standard deviation $\sigma$ of the 32 numbers $h_c$ of
the token, and returns
\begin{equation}
  \tilde{h}_c = \gamma_c \, \frac{h_c - \mu}{\sigma} + \beta_c ,
  \qquad c = 1, \dots, 32 ,
  \label{eq:layernorm}
\end{equation}
where the factors $\gamma_c$ and offsets $\beta_c$ are learned during the
training of the emulator and are the same for every cell. The mean $\mu$ and
the standard deviation $\sigma$, instead, are computed anew for every cell at
every call. The second operation is the output layer, which maps the 32
normalised numbers of the cell to two numbers, the predicted changes of $u$
and of $v$ over the next 100 steps. Each of them is a weighted sum of the 32
numbers plus a bias, with weights learned during training. In the following
we only consider $v$, whose prediction is
\begin{equation}
  \Delta v = \sum_{c=1}^{32} k_c \tilde{h}_c + b ,
  \label{eq:head}
\end{equation}
with weights $k_c$ and bias $b$. Everything in these two equations is linear,
except the division by $\sigma$. We now insert the decomposition of the token
given by the SAE, $\mathbf{h} = \sum_{f=1}^{512} z_f \mathbf{d}_f + \mathbf{e}$
(Eq.~\eqref{eq:sae-decoder}), where $\mathbf{e}$ is the small part of the token
that the SAE does not reconstruct. The mean of the token is then
$\mu = \sum_f z_f \bar{d}_f + \bar{e}$, where a bar denotes the mean over the
32 components, and so
$h_c - \mu = \sum_f z_f (d_{f,c} - \bar{d}_f) + (e_c - \bar{e})$. If $\sigma$
is taken at its actual value in the cell, substituting this into
Eqs.~\eqref{eq:layernorm} and~\eqref{eq:head} gives
\begin{equation}
  \Delta v = \frac{1}{\sigma} \sum_{f=1}^{512} z_f w_f + \epsilon + c_0 ,
  \qquad
  w_f = \sum_{c=1}^{32} k_c \gamma_c \left( d_{f,c} - \bar{d}_f \right) ,
  \label{eq:attribution-derivation}
\end{equation}
where $\epsilon = \sum_c k_c \gamma_c (e_c - \bar{e}) / \sigma$ is the part of
the prediction carried by the reconstruction error, and the constant
$c_0 = \sum_c k_c \beta_c + b$ is the same in every cell. The sum runs over all
512 features, but only the 16 active ones in the cell contribute, since all
other activations are zero. The contribution of feature $f$ is therefore
$c_f = z_f w_f / \sigma$. This is Eq.~\eqref{eq:attribution} of the main text.

\subsection{Selecting the splitting group}
\label{app:steering-selection}
Attribution identified the features that make the waist of a spot lose $v$
faster than the centre of a normal spot. We select the features that push the
prediction toward the split by more than about 2\% of the total difference on
the selection simulations, and in the same direction in each of the three
evaluation simulations. Ten features are selected, namely 429, 117, 474, 403,
506, 395, 213, 307, 336 and 384. Since we look for features that control
splitting, and not the pattern as a whole, we then remove each of these
features on its own and exclude those whose removal changes the number of spots
or the area they cover by more than 20\%. With this criterion, three features
are excluded. Without feature 429 all spots disappear, without 117 they cover
31\% more of the grid, and without 474 there are 25\% fewer of them. Removing
any of the other seven changes these quantities by at most 6\%. We call these
seven features, 403, 506, 395, 213, 307, 336 and 384, the \emph{splitting
group}.

\section{Stick feature: data, scoring and push}
\label{app:stick}
In this appendix we give the details of the study in Section~\ref{sec:stick}. The emulator,
SAE, data and figures are separate from those of
Sections~\ref{sec:model}--\ref{sec:steering}. Their code is in the accompanying
repository~\cite{saegrayscott}.

\subsection{Two regimes, data and regime-conditioned emulator}
\label{app:stick-data}
The two regimes use Eq.~\eqref{eq:gray-scott} on the same $64 \times 64$ periodic grid as
Section~\ref{sec:system}, with the same $D_u = 0.16$, $D_v = 0.08$, $\Delta t = 1$ and
five-point Laplacian. Both start from the same seeding recipe of 25 discs of radius 3 cells
with $u = 0.50$, $v = 0.25$. Table~\ref{tab:stick-regimes} summarises the two. The blob regime
is not the single regime of Section~\ref{sec:system}: it uses $F = 0.026$ instead of
$F = 0.022$, and we chose the pair of regimes to have one compact and one stick
population under the same dynamics.

The value $F = 0.026$ was chosen with a perturbation test at $k = 0.059$. A
$12 \times 3$ rectangle with $v = 0.5$ and $u = 0.5$ is placed at least 7 cells from any
component of a pattern that has run for 8000 steps, and we record the largest elongation
within 10 cells of the site, averaged over three seeds. At $F = 0.026$ it is 1.90 after
500 steps and 1.91 after 1000 steps, and it drops to 0.95 by 4000 steps. At $F = 0.022$ it
is 0.50 and 0.38. These values are below 1, the elongation of any component, because the
measurement is zero when no component is left near the site, so in part of the runs the
patch has disappeared.

\begin{table}[ht]
  \centering
  \caption{The two regimes of Section~\ref{sec:stick}. Coverage is the fraction of cells
    with $v > 0.25$; components are four-connected components of those cells with at least
    8 cells. The statistics are medians over 20 sampled states per regime and the last column
    is the fraction of covered cells in components with $E \ge 3$.}
  \label{tab:stick-regimes}
  \begin{tabular}{lccccccc}
    \hline
    Regime & $F$ & $k$ & Coverage & Components & Median $E$ & Max $E$ & Covered cells $E \ge 3$ \\
    \hline
    Blob & 0.026 & 0.059 & 0.171 & 24 & 1.19 & 2.62 & 0.06 \\
    Stick & 0.036 & 0.062 & 0.255 & 19 & 4.02 & 8.87 & 0.74 \\
    \hline
  \end{tabular}
\end{table}

The dataset contains one 160\,000-step trajectory at the blob parameters and one 40\,000-step
trajectory at the stick parameters, recorded every 100 steps after discarding the
initial transient. Each trajectory is split into contiguous blocks, and the examples are
joined with an integer regime label. Table~\ref{tab:stick-data} gives the split sizes.
Standardisation uses the combined training inputs, $u = 0.625 \pm 0.172$ and
$v = 0.119 \pm 0.110$, and the regime label is kept separate. One call of the emulator
advances 100 model steps. The blob regime decorrelates by half in about 1\,400 steps and the
stick regime in about 5\,000 steps, so one call is about 7\% and 2\% of the respective
half-time.

\begin{table}[ht]
  \centering
  \caption{Data split of Section~\ref{sec:stick}.}
  \label{tab:stick-data}
  \begin{tabular}{lccc}
    \hline
    Split & Blob examples & Stick examples & Total \\
    \hline
    Training & 1\,092 & 252 & 1\,344 \\
    Validation & 234 & 54 & 288 \\
    Test & 233 & 53 & 286 \\
    \hline
  \end{tabular}
\end{table}

The architecture and training protocol are those of Section~\ref{sec:model} and
Appendix~\ref{app:emulator}. The circular-convolution stack has widths
32-32-32-32-32-32-32 and dilations $1,2,4,8,4,2,1$, so the receptive field is 22 cells in
each direction. A learned regime vector of 32 numbers is added to every token after the
embedding layer, which adds 64 parameters to the 72\,866 of Appendix~\ref{app:emulator} and
gives 72\,930. The regime label is supplied at each call; it is not inferred from the state.
The emulator is trained for 80 epochs with the Adam optimiser, learning rate $10^{-3}$ with
cosine annealing and batches of 16 examples. The run took 3\,795~s and kept epoch 71.
Table~\ref{tab:stick-rmse} gives the single-call test errors. In the stick regime the
pattern changes so slowly that repeating the input has a lower RMSE than the emulator
(0.0028 against 0.0094), although both are below 0.01.

\begin{table}[ht]
  \centering
  \caption{Single-call test RMSE in standardised units for the emulator of
    Section~\ref{sec:stick}, overall and in each regime, compared with repeating the most
    recent input.}
  \label{tab:stick-rmse}
  \begin{tabular}{lccc}
    \hline
    & Overall & Blob regime & Stick regime \\
    \hline
    Emulator & 0.0329 & 0.0362 & 0.0094 \\
    Repeat input & 0.4942 & 0.5476 & 0.0028 \\
    \hline
  \end{tabular}
\end{table}

In the free rollout, ten calls are run from validation states of the blob regime. The RMSE
in standardised units is 0.0209, 0.0912 and 0.4275 after 1, 5 and 10 calls. After ten calls
the emulator coverage is 0.174 against 0.172 for the simulation, and the number of components
is 41 against 41. All free rollouts and push experiments use the blob regime label.

\subsection{Sparse autoencoder, labels and scores}
\label{app:stick-sae}
The SAE reads the block-6 tokens of the emulator of Appendix~\ref{app:stick-data}. It has a
32-number input and 512 features, and keeps the 16 largest activations. Training tokens
come from 300 training states and 60 validation states, half from each regime. The tokens are
pooled and shuffled, so the SAE is not told the regime of a token. The run trained for 120
epochs at learning rate $5 \times 10^{-4}$ and kept epoch 78. The reconstruction score of
Eq.~\eqref{eq:sae-score} is 0.989 on training and 0.989 on validation tokens (0.984 in the
blob regime and 0.992 in the stick regime). Seven principal components of the token
hold 95\% of its variance and 18 hold 99\%. Of the 512 features, 510 activate at least
once and 2 never activate; the median firing rate among active features is about
$7 \times 10^{-4}$.

For the component analysis we threshold $v$ at 0.25, take four-connected components with at
least 8 cells on the periodic grid, unwrap the coordinates around one reference cell, and
compute the covariance matrix
\begin{equation}
  \Sigma = \frac{1}{n-1} \sum_{i=1}^{n}
  \begin{pmatrix} r_i - \bar r \\ c_i - \bar c \end{pmatrix}
  \begin{pmatrix} r_i - \bar r & c_i - \bar c \end{pmatrix},
  \label{eq:stick-covariance}
\end{equation}
where $n$ is the number of cells. The elongation is $E = \sqrt{\lambda_1/\lambda_2}$ from its
eigenvalues, as in Eq.~\eqref{eq:stick-elongation}. We also record the area, the solidity
(area divided by convex-hull area), and the skeleton length, width and branch points from a
Zhang--Suen skeleton. Table~\ref{tab:stick-classes} gives the class rules and the number of
components in each split; Table~\ref{tab:stick-descriptors} compares the matched classes.

\begin{table}[ht]
  \centering
  \caption{Morphology classes of Section~\ref{sec:stick} and component counts in the
    validation and test splits.}
  \label{tab:stick-classes}
  \begin{tabular}{llcccc}
    \hline
    & & \multicolumn{2}{c}{Validation} & \multicolumn{2}{c}{Test} \\
    \cline{3-6}
    Class & Rule & Blob & Stick & Blob & Stick \\
    \hline
    Stick & $E \ge 3$, solidity $\ge 0.7$ & 62 & 540 & 83 & 530 \\
    Blob & $E \le 1.6$, solidity $\ge 0.7$, area 8--200 & 4\,965 & 486 & 4\,871 & 477 \\
    Labyrinth & solidity $< 0.5$ & 0 & 0 & 0 & 0 \\
    Other & remainder & 481 & 0 & 602 & 0 \\
    \hline
  \end{tabular}
\end{table}

For the primary comparison we match 486 blobs to 486 of the 540 validation sticks in the
stick regime. Each component is described by $\log(\text{area})$ and its mean $v$. Both
are standardised across the regime's sticks and blobs, and each stick, in random order, is
paired with the nearest unused blob in these two numbers. Because there are fewer blobs than
sticks, all blobs are used and the matched sticks remain larger and slightly less solid, as
Table~\ref{tab:stick-descriptors} shows. The secondary comparison repeats this inside the
blob regime with its 62 validation sticks and 62 matched blobs; on test it uses 83 sticks and
83 matched blobs.

\begin{table}[ht]
  \centering
  \caption{Mean descriptors of the matched validation sets in the stick regime.}
  \label{tab:stick-descriptors}
  \begin{tabular}{lcc}
    \hline
    & Stick & Matched blob \\
    \hline
    Components & 486 & 486 \\
    Elongation $E$ & 6.00 & 1.10 \\
    Area (cells) & 78.5 & 28.3 \\
    Solidity & 0.920 & 1.000 \\
    Skeleton length & 17.5 & 1.59 \\
    Skeleton width & 4.69 & 19.5 \\
    Branch points & 1.08 & 0 \\
    \hline
  \end{tabular}
\end{table}

The score of a feature is the component-mean AUROC. The activation of the feature is
averaged over the cells of a component, and AUROC is the probability that a randomly chosen
stick component has a higher mean than a randomly chosen blob component, with ties counted
as half. The permutation null shuffles the matched labels 1\,000 times and takes the maximum
over the 512 features; the 95th percentile is 0.555 and the observed $p$-value is 0.001.
The bootstrap resamples components with replacement 1\,000 times. The feature is chosen on
the validation split and scored on the test split. Feature 473 is selected as a control
with a firing rate close to feature 159 but $|\text{correlation with } E| < 0.10$ and
$|\text{AUROC} - 0.5| < 0.08$; it scores 0.500 on both splits. The mean activation of
feature 159 is 2.75 on stick components and 2.05 on matched blob components in the
validation set, and its component score correlates 0.86 with $E$. Feature 74 has mean
activation 0.48 on blobs and 0.22 on sticks in the same comparison. The linear probes are
ridge regressions from the 32 token values at blocks 4, 5 and 6, with no hidden layer. They
reach AUROC 1.000 for the binary label at all three layers and $R^2 = 0.981, 0.983, 0.983$
for continuous $E$. Table~\ref{tab:stick-scores} collects the scores.

\begin{table}[ht]
  \centering
  \caption{Scores of Section~\ref{sec:stick}. Validation is used to select the feature
    and test is held out. Transfer applies feature 159 to the blob regime without
    refitting.}
  \label{tab:stick-scores}
  \begin{tabular}{lcc}
    \hline
    Measurement & Validation & Test \\
    \hline
    Feature 159, stick vs blob (stick regime) & 1.000 & 1.000 \\
    Permutation null, 95th percentile & 0.555 & -- \\
    Permutation $p$ (max over 512) & 0.001 & -- \\
    Bootstrap 95\% interval for 159 & 1.000--1.000 & -- \\
    Feature 74, blob vs stick (stick regime) & 1.000 & 1.000 \\
    Feature 74, stick vs blob (blob regime) & 0.998 & 0.961 \\
    Feature 159 applied to the blob regime (transfer) & -- & 0.534 \\
    Control feature 473 & 0.500 & 0.500 \\
    Linear probe, binary, blocks 4/5/6 & -- & 1.000 \\
    Linear probe, continuous $R^2$, blocks 4/5/6 & -- & 0.981 / 0.983 / 0.983 \\
    \hline
  \end{tabular}
\end{table}

\subsection{Holding the stick feature on}
\label{app:stick-push}
The push uses 120 blob-regime test states, spaced evenly through the test block. For each
state, three random cells are chosen as sites. To build the footprint, a real stick component
$C$ is taken from a stick-regime state. The activation of feature 159 is masked by $C$, clipped
at zero and divided by its maximum, then blurred with a Gaussian of width $\sigma = 1.2$
cells on the periodic grid. The three copies are placed at the sites and combined by the
pointwise maximum, Eq.~\eqref{eq:stick-footprint}. At every call Eq.~\eqref{eq:stick-push}
is applied to the block-6 tokens of all cells, with $a = 4\bar{h}$ and $\bar{h}$ the mean norm of the
initial state's block-6 tokens. The control uses $a = 0$ and the same encode/decode path. Both runs
follow the emulator on its own predictions for 20 calls.

We measure, within 8 cells of any site, the share of cells that belong to an elongated
component ($E \ge 3$) and the number of such components. We also record the share over the
whole grid and the coverage. Intervals are 95\% bootstrap intervals over the 120 states, and
one state is 0.83 percentage points of the near-site share. Table~\ref{tab:stick-push} gives
the outcomes at call 20. The near-site share is 3.1\%, 10.7\%, 26.1\% and 14.8\% at calls
4, 5, 8 and 20 with the push, and 0.9\%, 1.1\%, 1.9\% and 2.9\% in the control. The sweep
uses $a = 0, 2\bar{h}, 4\bar{h}, 6\bar{h}$ and gives a final near-site share of 2.9\%, 2.6\%, 14.8\% and 35.6\%.

\begin{table}[ht]
  \centering
  \small
  \caption{Outcomes of the push at call 20, averaged over 120 blob-regime test states. The
    intervals are 95\% bootstrap intervals over states; pp denotes percentage points.}
  \label{tab:stick-push}
  \begin{tabular}{lccc}
    \hline
    Outcome at call 20 & Without push & With push & Difference [95\% interval] \\
    \hline
    Share of near cells in elongated components & 2.9\% & 14.8\% & +11.9 pp [10.0, 13.7] \\
    Elongated components near a site & 0.38 & 2.22 & +1.84 [1.62, 2.05] \\
    Cells in elongated components, whole grid & 1.5\% & 3.0\% & +1.6 pp [1.2, 1.9] \\
    Coverage & 18.1\% & 18.8\% & +0.6 pp [0.4, 0.9] \\
    \hline
  \end{tabular}
\end{table}

\begin{figure}[t]
  \centering
  \includegraphics[width=\textwidth]{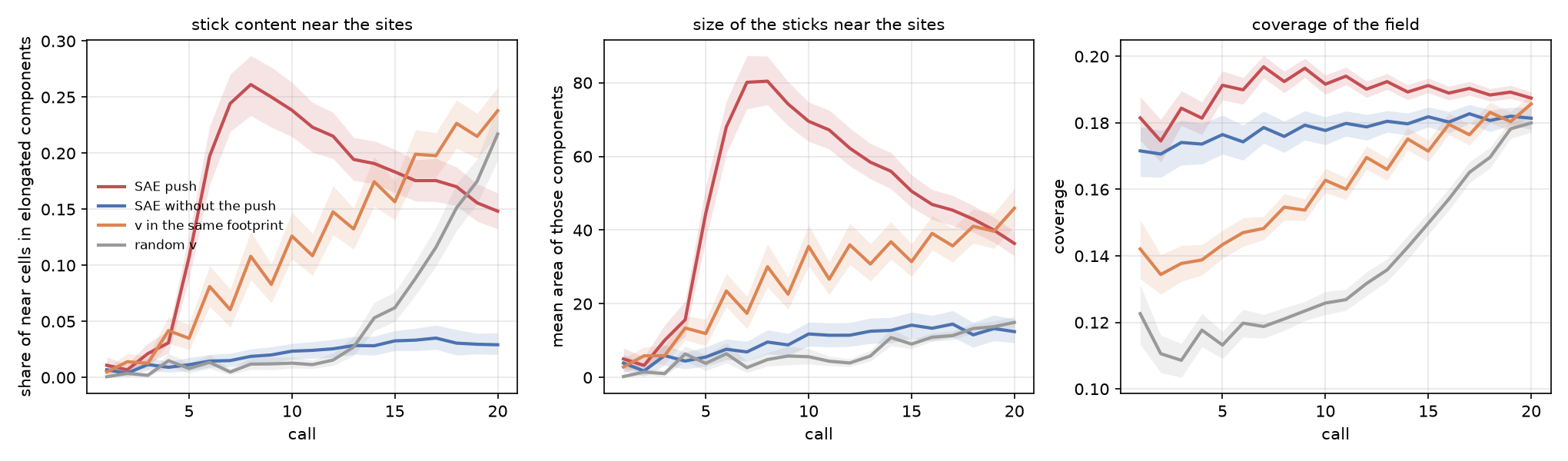}
  \caption{Controls for the push, at the same sites and strength. The three
    panels show, over 20 calls, the near-site share of cells in elongated
    components, the mean area of those components and the coverage of the
    field. The SAE push is compared with the same SAE path without added
    activation, with adding $v$ in the same footprint and with adding a random
    smooth pattern in $v$. The push acts within five calls and makes large
    components; the stick-shaped $v$ addition acts more slowly, and the random
    addition fragments the field.}
  \label{fig:stick-controls}
\end{figure}

For the field controls we repeat the run at the same sites with the same footprint, but add
a change to $v$ at every call instead of adding to the SAE activation. The target RMS change is
measured near the sites on the first call of the push, as the root mean square of the
difference in $v$ between the pushed and unpushed run at call 1. Two patterns are used: a
smooth random pattern with support where the footprint is nonzero, and the footprint itself.
Both field controls use the same SAE round-trip with zero added activation, so all conditions
share the reconstruction error. Table~\ref{tab:stick-controls} gives the outcomes and
Fig.~\ref{fig:stick-controls} shows the time series. The field
controls also lose coverage early: the random addition lowers coverage to about 0.12,
against 0.19 for the push. The push is not the only route to sticks; its advantage is speed
and the size of the components it creates early.

\begin{table}[ht]
  \centering
  \caption{Near-site share of cells in elongated components and mean area (in cells) of
    those components at calls 8 and 20, for the push and the controls. Intervals are 95\%
    bootstrap intervals over 120 states.}
  \label{tab:stick-controls}
  \begin{tabular}{lcccc}
    \hline
    Condition & Share call 8 & Share call 20 & Area call 8 & Area call 20 \\
    \hline
    SAE push & 26.1\% [23.4, 28.7] & 14.8\% [13.2, 16.4] & 80.4 & 36.4 \\
    SAE without push & 1.9\% [1.2, 2.5] & 2.9\% [2.0, 4.0] & 9.6 & 12.4 \\
    $v$ in same footprint & 10.8\% [8.7, 13.0] & 23.8\% [21.6, 25.9] & 30.1 & 46.0 \\
    Random $v$ & 1.2\% [0.7, 1.8] & 21.7\% [19.3, 24.2] & 4.9 & 14.9 \\
    \hline
  \end{tabular}
\end{table}

\subsection{Limitations}
\label{app:stick-limitations}
\begin{itemize}
  \item \textbf{One feature and footprint.} Held-out component AUROC is 1.000 within the
        stick regime, but the push uses one feature (159) on one footprint at three
        random sites. It is compared with the same SAE path at zero added activation, not
        with other features, footprints or sites, so it cannot show that the effect is
        specific to feature 159.
  \item \textbf{Not unique to the SAE.} A stick-shaped $v$ addition at the same sites also
        creates sticks, though later and smaller at call 8; a random $v$ addition fragments
        the field and produces many small components late. The feature's advantage is speed
        and component size, not the ability to make sticks at all.
  \item \textbf{Push strength.} At $a = 2\bar{h}$ the effect is indistinguishable from the control;
        the reported run uses $4\bar{h}$, and $6\bar{h}$ gives a larger final share (35.6\%). The push is
        moderate, and the field stays in the blob regime (coverage 18.1\% to 18.8\%).
  \item \textbf{Thresholded classes.} The feature separates $E \ge 3$ from $E \le 1.6$; the
        token-only linear probe reaches AUROC 1.000 for that binary class and $R^2 = 0.98$
        for continuous $E$. The SAE feature itself is a thresholded class detector, not a
        calibrated scalar measurement.
  \item \textbf{Component samples.} On validation we compare 486 sticks with 486 matched
        blobs; on test, 530 sticks with 477 blobs. The second comparison, in the blob regime,
        uses 62 validation and 83 test sticks. Matching is greedy on $\log(\text{area})$ and
        mean $v$, not exact: with fewer blobs than sticks, all blobs are used and the matched
        sticks stay larger and less solid, so AUROC alone does not exclude an area or
        solidity component. Orientation, curvature and branching are not matched either.
  \item \textbf{Regimes.} The main comparison is within the stick regime. A second
        comparison is within the blob regime, and feature 159 does not transfer to it
        (0.534 test). The cross-regime comparison is not used for selection.
  \item \textbf{SAE capacity.} The SAE rebuilds 99\% of token variance; two features never
        activate; the token has only 7 principal components for 95\% of its variance.
  \item \textbf{One blob regime.} The stick perturbation at $F = 0.026$ decays by 4\,000
        steps, so longer-lived effects cannot be seen.
  \item \textbf{Elongation is global.} Branched, ring-like or folded components can have high
        $E$ without being straight sticks; a labyrinth can have low $E$ despite looking
        elongated.
  \item \textbf{No laboratory experiment.} A physical Gray--Scott preparation cannot be given
        a change to a network's activations.
\end{itemize}

\bibliographystyle{unsrturl}
\bibliography{references}

\end{document}